\documentclass{aa}

\newcommand{\hb}{H$\beta$}
\newcommand{\ha}{H$\alpha$}

\newcommand{\oiii}{[O\,{\footnotesize III}]}
\newcommand{\oii}{[O\,{\footnotesize II}]}
\newcommand{\nii}{[N\,{\footnotesize II}]}
\newcommand{\sii}{[S\,{\footnotesize II}]}

\newcommand{\dn}{$D_n 4000$}

\usepackage{graphicx}
\usepackage{txfonts}
\usepackage{lipsum}
\usepackage{subcaption}         
\usepackage{lscape}             
\usepackage{placeins}           
\usepackage{booktabs}
\usepackage[dvipsnames]{xcolor}
\usepackage[colorlinks=true, citecolor=blue]{hyperref}

\begin{document}

   \title{A universal mass fundamental plane and elevated stellar velocity dispersion for quiescent galaxies at $1 < z < 5$}
%

\author{K.~Ito\inst{1,2}
\and F.~Valentino\inst{1,2}
\and P.~Zhu\inst{1,2}
\and A.~Pensabene\inst{1,2}
\and W.~M.~Baker\inst{3} 
\and M.~Tanaka\inst{4,5}
\and J.~Antwi-Danso\inst{6}
\and G.~Brammer\inst{1,7}
\and D.~Ceverino\inst{8,9}
\and A.~L.~Faisst\inst{10}
\and A.~Gallazzi\inst{11}
\and S. ~Gillman\inst{1,2}
\and M.~L.~Hamadouche\inst{12}
\and M.~Hirschmann\inst{13}
\and C.~K.~Jespersen\inst{6,14,15,16}
\and T.~Kakimoto\inst{4,5}
\and M.~Kubo\inst{17}
\and M.~Onodera\inst{4,5}
\and R.~Shimakawa\inst{18}
\and K.~E.~Whitaker\inst{12,1}
}

   \institute{
Cosmic Dawn Center (DAWN), Copenhagen, Denmark
\and
DTU Space, Technical University of Denmark, Elektrovej 327, DK2800 Kgs. Lyngby, Denmark
\and
DARK, Niels Bohr Institute, University of Copenhagen, Jagtvej 155A, DK-2200 Copenhagen, Denmark 
\and
Department of Astronomical Science, The Graduate University for Advanced Studies, SOKENDAI, 2-21-1 Osawa, Mitaka, Tokyo 181-8588, Japan
\and 
National Astronomical Observatory of Japan, 2-21-1 Osawa, Mitaka, Tokyo 181-8588, Japan
\and
David A. Dunlap Department of Astronomy and Astrophysics, University of Toronto, 50 St. George Street, Toronto, Ontario, M5S 3H4, Canada
\and 
Niels Bohr Institute, University of Copenhagen, Jagtvej 128, 2200 Copenhagen N, Denmark
\and
Departamento de Fisica Teorica, Modulo 8, Facultad de Ciencias, Universidad Autonoma de Madrid, 28049 Madrid, Spain
\and 
CIAFF, Facultad de Ciencias, Universidad Autonoma de Madrid, 28049 Madrid, Spain
\and 
Caltech/IPAC, MS 314-6, 1200 E. California Blvd. Pasadena, CA 91125, USA
\and
INAF - Osservatorio Astrofisico di Arcetri, Largo Enrico Fermi 5, 50125 Firenze, Italy
\and
Department of Astronomy, University of Massachusetts, Amherst, MA 01003, USA
\and
\'Ecole Polytechnique F\'ed\'erale de Lausanne (EPFL), Observatoire de Sauverny, Chemin Pegasi 51, CH-1290 Versoix, Switzerland
\and
Department of Statistical Sciences, University of Toronto, Toronto, ON M5S 3G3, Canada
\and 
Canadian Institute for Theoretical Astrophysics, University of Toronto, Toronto, M5S 3H8, Ontario, Canada
\and
Department of Astrophysical Sciences, Princeton University, Princeton, NJ 08544, USA
\and
Department of Physics and Astronomy, School of Science, Kwansei Gakuin University, 2-1 Gakuen, Sanda, Hyogo 669-1337, Japan
\and
Waseda Institute for Advanced Study (WIAS), Waseda University, 1-21-1 Nishi-Waseda, Shinjuku, Tokyo 169-0051, Japan
}   
\date{Received September 30, 20XX}

 
  \abstract{We present an analysis of the dynamical properties of 96 quiescent galaxies at $1.3<z<4.6$ ($z=2.7$ on mean) with $\log{(M_\star/M_\odot)}=9.6$-$11.6$ ($\log{(M_\star/M_\odot)}=10.8$ on mean), using JWST/NIRCam imaging and JWST/NIRSpec grating spectra. 
  This sample is drawn from the DeepDive program and an archival search of the DAWN JWST Archive for grating spectra of quiescent galaxies. 
  The resulting large sample of quiescent galaxies with consistently measured stellar velocity dispersions and effective radii enables us to constrain dynamical scaling relations across the first $1-5$ Gyr from the Big Bang. 
  We find significant redshift evolution in the stellar velocity dispersion--stellar mass relation over $1.3<z<4.6$, which shows stellar velocity dispersion increases toward higher redshift, parameterized as $\sigma_\star\propto(1 + z)^{0.53\pm0.18}$. 
  Moreover, quiescent galaxies are found to lie on the same mass fundamental plane, the relation among effective radius, stellar mass, and stellar velocity dispersion, throughout $z\sim1.3-4.6$. This is likely because the elevated stellar velocity dispersions are compensated by smaller sizes at higher redshift following the virial theorem.
  We further derive dynamical masses using the stellar velocity dispersion and effective radius. They are strongly correlated with stellar mass, but some ($\sim10\%$ of the total sample) galaxies have lower dynamical mass than stellar mass, suggesting that the inferred stellar mass-to-light ratio is overestimated, one of which possible reasons are the assumption of Kroupa initial mass function may be wrong.
  Using toy models, we find that major or minor mergers cannot solely explain the observed evolution of the stellar velocity dispersion--stellar mass relation and the size--stellar mass relation simultaneously, as envelope accretion of faint satellites cannot. Progenitor bias alone cannot explain the observed trend either, because, even at similar formation epochs, lower-redshift galaxies are larger than higher-redshift galaxies. Our results therefore suggest that multiple phenomena contribute to the evolution of the dynamical scaling relations at $1<z<5$.}

   \keywords{galaxies: evolution - galaxies: high-redshift - galaxies: stellar content -  galaxies: elliptical and lenticular, cD - galaxies: kinematics and dynamics}

   \maketitle
   \nolinenumbers


\section{Introduction}
In the local Universe, massive early-type galaxies follow a relation among effective radius, luminosity, and stellar velocity dispersion, known as the fundamental plane \citep[e.g.,][]{djorgovski_1987}. Variations in stellar populations affect the stellar mass-to-light ratio and hence the luminosity at fixed stellar mass. A mass fundamental plane, in which luminosity is replaced by stellar mass, has therefore also been investigated \citep[e.g.,][]{Hyde_2009}. Projection of the mass fundamental plane, such as the stellar velocity dispersion--stellar mass relation \citep[e.g.,][]{faber_1976, Zahid_2016} and the size--stellar mass relation \citep[e.g.,][]{vanderwel_2014}, have also been extensively studied.

The redshift evolution of these relations of quiescent galaxies, i.e., galaxies with low levels of star-formation activity, provides insights into their dynamical evolution after quenching. Major and minor mergers can change galaxy sizes and stellar velocity dispersions in different ways \citep[e.g.,][]{Bezanson_2009, Nipoti_2025}. In addition, if newly quiescent galaxies at lower redshift have different dynamical properties from those of galaxies that quenched earlier, the average dynamical properties of the population can change, an effect known as progenitor bias \citep[e.g.,][]{Poggianti_2013, Belli_2015, Fagioli_2016}. 

Over the past decades, quiescent galaxies have been identified even at $z>2$. Stellar absorption features in sufficiently deep spectra allow their stellar velocity dispersions to be measured even at these high redshifts. Before the James Webb Space Telescope (JWST) began scientific operations, sensitive near-infrared spectrographs on 8--10 m ground-based telescopes enabled such measurements for some massive ($\log{(M_\star/M_\odot)\geq11}$) quiescent galaxies at $z>2$ \citep[e.g.,][]{vandokkum_2009, Hill_2016,tanaka_2019,esdaile_2021, forrest_2022}.

These observations have enabled studies of the scaling relations of quiescent galaxies beyond the local Universe. Studies covering different redshift ranges out to $z\sim2$ have reached differing conclusions on the evolution of the stellar velocity dispersion. Some have reported higher stellar velocity dispersions than in the local Universe at fixed stellar mass \citep[e.g.,][]{Belli_2014a, Cannarozzo_2020} or at fixed dynamical mass \citep[e.g.,][]{vandesande_2013}, whereas others have found no significant evolution \citep[e.g.,][]{Zahid_2016, Damjanov_2022}. There is broader agreement on the size--stellar mass relation: quiescent galaxies have smaller sizes at higher redshift at fixed stellar mass, a trend observed out to $z\sim3$ \citep[e.g.,][]{vanderwel_2014, Mowla_2019}. Previous studies also found that quiescent galaxies remain consistent with the local mass fundamental plane out to $z\sim2$ \citep[e.g.,][]{Bezanson_2013,deGraaff_2021,stockmann_2021}. However, the difficulty of obtaining spectra with sufficient signal-to-noise ratios limited samples with stellar velocity dispersion measurements at $3<z<5$ to a small number of bright sources. This made it difficult to establish scaling relations at this epoch \citep[also see ][]{forrest_2022}. Differences in sample selection, measurement methods, and data quality have also complicated efforts to combine measurements from different studies and trace redshift evolution. 

JWST has revolutionized studies of quiescent galaxies in the early Universe. Increasing numbers of quiescent galaxies at $z\sim2-7$ are being identified photometrically \citep[e.g.,][]{carnall_2022, valentino_2023, Baker_2025b} and spectroscopically \citep[e.g.,][]{carnall_2023b,d'eugenio_2023, baker_2024, park_2024, Slob_2024, weibel_2025, deGraaff_2024, Ito_2026a, Baker_2026,Zhang_2026, Edward_2026}. Studies of photometrically selected samples now trace size evolution at the population level out to $z\sim5$, extending the previously observed trend of smaller sizes at higher redshift at fixed stellar mass \citep[e.g.,][]{ito_2024, wright_2024, Yang_2025, Kawinwanichakij_2025, Scarpe_2026}. 

Deep JWST/NIRSpec spectra also allow stellar kinematics to be constrained through stellar absorption lines. Observations with the NIRSpec integral field unit (IFU) have revealed spatially resolved kinematics in quiescent galaxies at $z\sim2-5$ \citep[e.g.,][]{d'eugenio_2023, Pascalau_2026, Forrest_2026, Newman_2026}, although the number of such studies remains limited. An essential next step is therefore to build a large sample of stellar velocity dispersion measurements for statistical studies at high redshift. Spatially integrated spectra obtained with the NIRSpec microshutter array (MSA) provide a way to achieve this, following the approach used in ground-based studies \citep[see also][for extraction of spatially resolved information from MSA spectra]{Slob_2025}.

In this paper, we study the dynamical properties of 96 quiescent galaxies spanning $9.6<\log{(M_\star/M_\odot)}<11.6$ and $1.3 < z < 4.6$, selected from the compilation of JWST/NIRSpec grating observations presented by \citet{Ito_2026a}. We measure stellar velocity dispersion from deep, spatially integrated NIRSpec grating spectra and investigate the redshift evolution of the stellar velocity dispersion--stellar mass relation. We also test whether quiescent galaxies remain consistent with the local mass fundamental plane out to $z\sim5$. The broad redshift coverage of our sample allows us to constrain the dynamical evolution of early quiescent galaxies and their connection to local massive ellipticals.

This paper is organized as follows. In Section \ref{sec:Sample}, we describe the galaxy sample and the JWST data used in this study. Section \ref{sec:measurement} presents our measurements of stellar velocity dispersion (Section \ref{subsec:ppxf}) and morphological properties (Section \ref{subsec:morph}), together with the dynamical mass derived from them (Section \ref{subsec:dynamicalmass}). In Section \ref{sec:result}, we present the stellar velocity dispersion--stellar mass relation (Section \ref{subsec:sigmamass}), the size--stellar mass relation (Section \ref{subsec:sizemass}), and the mass fundamental plane (Section \ref{subsec:mfp}). We also present the dynamical masses (Section \ref{subsec:IMF}). We discuss the implications of the observed evolution of the dynamical scaling relations in Section \ref{sec:discussion} and summarize our findings in Section \ref{sec:summary}. Throughout this work, magnitudes are reported in the AB system \citep{oke_1983}. We adopt a $\Lambda$ cold dark matter cosmology with $\Omega_{\rm m} = 0.3$, $\Omega_{\Lambda} = 0.7$, and $H_0 = 70\,\mathrm{km\,s^{-1}\,Mpc^{-1}}$. 

\section{Sample and data}
\label{sec:Sample}
We used the galaxy sample, catalogs, and JWST/NIRSpec grating (nominal $R\sim1000$) spectra compiled in \citet{Ito_2026a}. Here, we briefly summarize the data and sample selection. \citet{Ito_2026a} selected quiescent galaxies with grating spectra from the DAWN JWST Archive (DJA) \footnote{\url{https://dawn-cph.github.io/dja/index.html}} and combined them with ten quiescent galaxies at $z\sim3-4$ observed as primary targets in the DeepDive program (PID \#3567, PI: Valentino). Galaxies were selected as quiescent if they satisfied at least one of three criteria: high \dn\ values (\dn\ $>1.3$), red $UVJ$ colors, or low specific star formation rates inferred from photometric SED fitting. For the last criterion, galaxies were required to lie more than 1\, dex below the star formation main sequence (SFMS) defined by \citet{schreiber_2015}. The three selections overlap substantially (approximately 90\%). The resulting sample comprises 136 quiescent galaxies at $1<z<5$ with JWST/NIRSpec grating spectra and is publicly available\footnote{\url{https://doi.org/10.5281/zenodo.18508154}}. The spectra were uniformly reduced using {\sc MSAExp} \citep{brammer_2023_msaexp,heintz_2025, degraaff_2024_rubies}, with the full redward extent of each spectrum recovered as described by \cite{valentino_2025} and \citet{pollock_2025} (\textsc{v4})\footnote{\url{https://doi.org/10.5281/zenodo.15472353}}. Stellar masses are obtained by photometric SED fitting with {\sc Bagpipes} \citep{carnall_2018} under the assumption of Kroupa initial mass function \citep[IMF,][]{kroupa_2001}.

For this study, we applied additional criteria to ensure reliable measurements of the dynamical and morphological measurements. We first restricted the sample to galaxies at $z_{\rm spec}>1.3$. At this redshift, the F115W filter samples a rest-frame wavelength of approximately $0.5\, \mu\mathrm{m}$. We also excluded flagged sources with uncertain stellar velocity dispersion measurements (see Section \ref{subsec:ppxf}) and sources for which robust morphological parameters could not be obtained (see Section \ref{subsec:morph}).

The final sample used in this study comprises 96 galaxies. Their mean stellar mass is $\log{(M_\star/M_\odot)}=10.8$ (range: $\log{(M_\star/M_\odot)}=9.6-11.6$), and their mean redshift is $z=2.7$ (range: $1.34<z<4.62$). These galaxies were selected from various observing programs, resulting in an inhomogeneous sample in terms of sensitivity of spectra and galaxy properties. Overall, it is biased toward higher stellar masses compared with a sample drawn uniformly from the stellar mass function \citep[e.g.,][]{weaver_2022_smf, Baker_2025b, Shuntov_2026}, which is likely because bright targets are typically selected for spectroscopic follow-up. In addition, this sample is skewed toward higher redshift ($z>3$) compared to the number density evolution of quiescent galaxies \citep[e.g.,][]{valentino_2023, Baker_2025b}, likely because a significant amount of the sample consists of galaxies observed as part of the DeepDive program or GO PID \#3543 \citep[the Early eXtragalactic Continuum and Emission Line Survey, EXCELS,][]{carnall_2024}.

\section{Dynamical modeling}
\label{sec:measurement}

\subsection{Stellar velocity dispersion measurement}
\label{subsec:ppxf}
We measure the stellar velocity dispersion by fitting stellar templates to the NIRSpec spectra using the penalized pixel-fitting algorithm (\textsc{pPXF}, \citealt{cappellari_2017,cappellari_2023}). We followed the same procedure as \citet{Ito_2026}, who analyzed a low-mass ($\log{(M_\star/M_\odot)}=9.6$) quiescent galaxy at $z=2.1$ that is included in our sample. 

We used templates from the flexible stellar population synthesis (FSPS) models \citep{conroy_2010} based on the MILES stellar libraries \citep{Sanchez-Blazquez_2006, falcon-barroso_2011}. The template metallicity spanned $-1.75\leq{\rm [M/H]}\leq0.25$, and the stellar age was restricted to $0<t<t_z$, where $t_z$ is the cosmic age of the Universe at the observed redshift. We smoothed the templates to match the wavelength-dependent instrumental resolution of NIRSpec. 
Previous studies have found that the effective resolving power of NIRSpec can exceed the values provided in the JWST Users Documentation (JDox)\footnote{\url{https://jwst-docs.stsci.edu/jwst-near-infrared-spectrograph/nirspec-instrumentation/nirspec-dispersers-and-filters\#gsc.tab=0}}.
Following \citet{deGraaff_2024}, we therefore adopted the wavelength-dependent resolving power from JDox multiplied by a factor of 1.3. The exact correction factor can vary with source morphology and position within the slit \citep[e.g.,][]{Slob_2024}. However, this variation does not significantly affect our measurements. 

We fitted the rest-frame wavelength range $0.37\,{\rm \mu m}<\lambda< 0.72\,{\rm \mu m}$, over which the MILES templates provide suitable spectral coverage and resolution. The fitting procedure consisted of two steps. In the first step, we determined the stellar velocity dispersion and redshift. To reduce the impact of the imperfect flux calibration, we fitted the continuum shape of each spectrum and template with a third-order B-spline and divided them by the corresponding fit before running \textsc{pPXF}.  Because we used only stellar templates in this fitting step, we masked regions potentially affected by emission from \ha, \nii, \oiii, \hb, and \oii\ for all sources, as well as \sii\ for some sources. We also masked the NaID absorption feature, which can be contaminated by an additional contribution from the neutral interstellar medium, as observed in high-redshift quiescent galaxies \citep[e.g.,][]{davies_2024, belli_2024, Taylor_2026, Zhu_2026}. We included a second-order additive polynomial to account for possible residuals from imperfect background subtraction. To estimate the uncertainties, we repeated the fit for 500 realizations of each spectrum, adding random noise according to the observed spectral uncertainties. We adopted the standard deviation of the resulting distribution of best-fit values as the $1\sigma$ uncertainty on each parameter. The tests described in Appendix \ref{app:ppxftest} confirmed that the measured stellar velocity dispersions are robust to changes in the order of the additive polynomial and the choice of stellar templates.

\begin{figure*}
    \centering
    \includegraphics[width=0.9\linewidth]{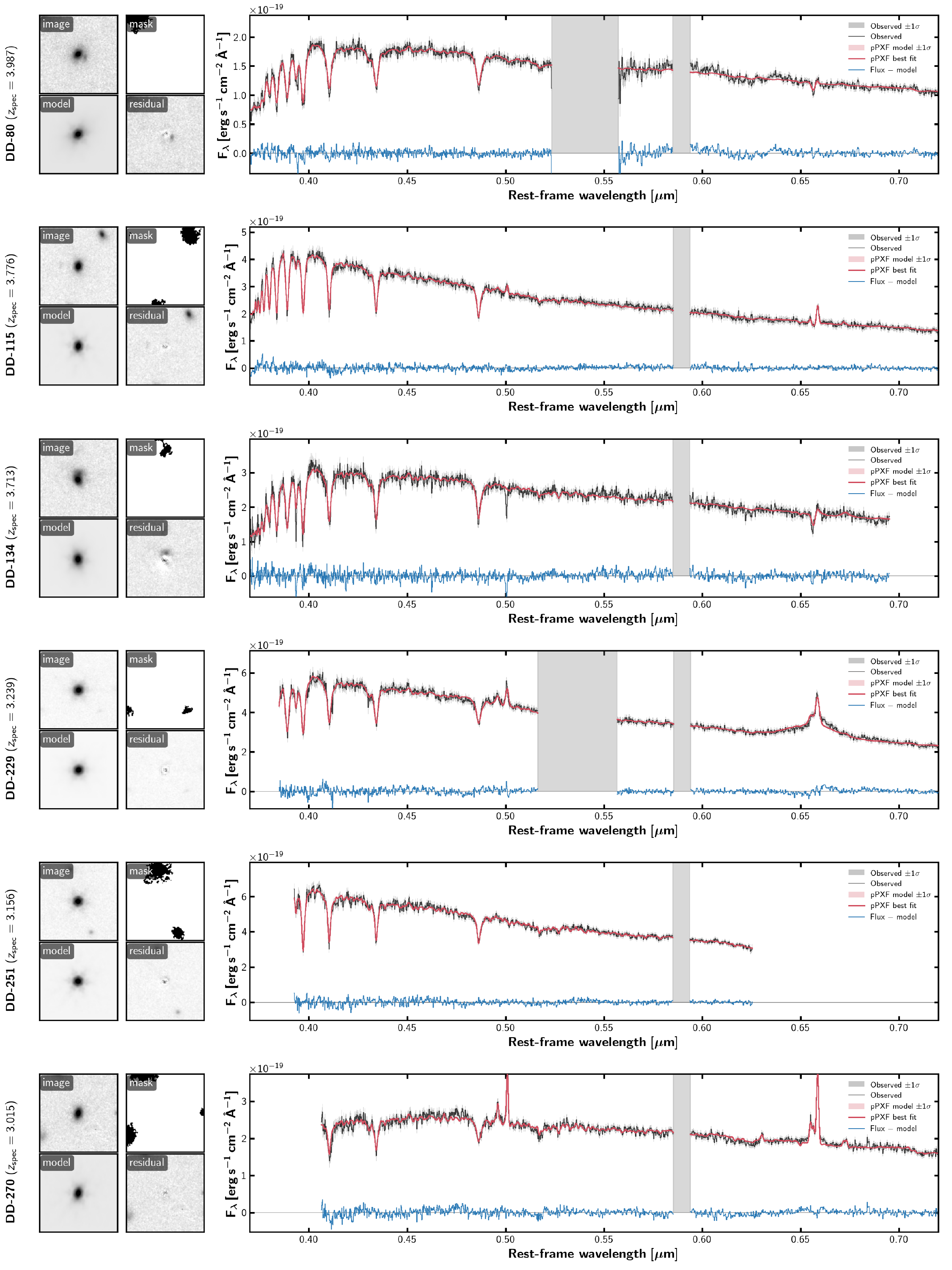}
    \caption{Example of S\'ersic profile fitting to NIRCam images (left) and \textsc{pPXF} fitting to NIRSpec spectra (right) for the six sources with the highest spectral S/N taken from the DeepDive program. For each source, the four panels on the left at each row show the F444W science image, mask, best-fit S\'ersic model, and residual image, respectively. Each image panel covers $4.8$\arcsec$\times$$4.8$\arcsec. The right panel in each row shows the observed spectrum and the best-fit model from the second fitting step as black and red solid lines, respectively. Shaded regions in the corresponding colors indicate their $1\sigma$ uncertainties. The gray masked regions are either the CCD gap or the masked NaID absorption line. The differences between observed spectra and models are shown in a blue line.}
    \label{fig:messummary}
\end{figure*}

In the second step, we fitted the original spectra, without continuum normalization, to determine stellar metallicities and ages. We fixed the stellar velocity dispersion and redshift to the best-fit values from the first step. We included a second-order multiplicative polynomial and emission-line templates, but no additive polynomial. Because emission lines were modeled explicitly, only the NaID feature was masked this time. We modeled narrow emission lines with Gaussian profiles and included additional broad components for H$\alpha$ and H$\beta$ where they were clearly present (see \citealt{Valentino_2026}; Shibanuma, in prep.). As in the first step, we repeated the fit for 500 noise realizations and estimated the parameter uncertainties from the resulting distributions. Examples of the fits from this second step are shown in Figure \ref{fig:messummary}. 

We flagged and excluded sources with large relative uncertainties in stellar velocity dispersion ($\delta\sigma_\star/\sigma_\star>1$). Visual inspection identified four additional sources without usable stellar absorption features, which we also excluded. In total, 11 sources were flagged and excluded from subsequent analyses.

The measured stellar velocity dispersion is not necessarily the stellar velocity dispersion within the effective radius, depending on the spatial profile of galaxies and the position in the NIRSpec MSA shutter. Therefore, we correct the observed stellar velocity dispersions, $\sigma_{\rm \star,obs}$, to those within the effective radius, i.e., $\sigma_{\star,e}$. The procedure is described in Appendix \ref{app:sigmacorr}. 
For the final sample, the correction factor $\sigma_{\star, e}/\sigma_{\rm \star,obs}$ has a mean of $1.03$ and ranges from $0.95$ to $1.21$. We use the corrected dispersion throughout this paper to facilitate consistent comparison with the literature. Our results do not change significantly if this correction is omitted.

\subsection{S\'ersic profile modeling}
\label{subsec:morph}

We derived effective radii and other morphological parameters by fitting S\'ersic profiles \citep{sersic_1968} to the NIRCam images, following the procedure used in \citet{Ito_2026}. We first prepared $4.8$\arcsec$\times4.8$\arcsec\ science and uncertainty image cutouts centered on each galaxy from the DJA version 7 mosaics \citep{valentino_2023}. We performed the fits using the Bayesian code \texttt{PySersic} \citep{pysersic} and the point spread functions (PSFs) constructed for each field by \citet{Genin2025}. Neighboring sources identified with Source Extraction and Photometry (\texttt{SEP}) were masked during the fitting. We adopted the posterior mean as the estimate of each parameter. We fitted the F115W, F150W, F200W, F277W, F356W, and F444W images wherever the target was detected with $S/N>30$. Morphological information of one target, DJA-71, is taken from our previous work \citep{valentino_2025}, because the PSF is not available in \citet{Genin2025}. Examples of the fits are shown in Figure \ref{fig:messummary}.

Because our sample spans a wide redshift range, it is important to use the morphological properties at the same rest-frame wavelength. Therefore, the effective radius at the rest-frame $0.5\, {\rm \mu m}$ is determined from the best-fit power-law function for the effective radius as a function of the pivot wavelength at each filter. The effective radii generally decrease with increasing wavelength, consistent with previous studies of quiescent galaxies at similar redshifts \citep[e.g.,][]{vanderwel_2014, ito_2024, Scarpe_2026}. We use the resulting semi-major-axis effective radius at rest-frame $0.5\, {\rm \mu m}$ ($R_{\rm e, 0.5\mu m,smj}$) throughout this paper. 

Some galaxies exhibit features that are not well described by a single S\'ersic profile, such as merger signatures or spiral arms, and may affect the reliability of the measured sizes. We therefore exclude size measurements in filters for which the fits yield a reduced chi-square of $\chi_\nu^2 > 3$ when determining the effective radius at a rest-frame wavelength of $0.5\,{\rm \mu m}$. 
If there are no size measurements usable for estimating $R_{\rm e, 0.5\mu m,smj}$ due to this cut, we excluded such sources from subsequent analyses. Also, we excluded sources whose $R_{\rm e, 0.5\mu m,smj}$ is constrained by size measurements at only $\lambda_{\rm rest}<0.5{\rm \mu m}$. In total, 20 sources are flagged, including three that were also flagged in the \textsc{pPXF} fitting.

\subsection{Dynamical mass estimate}
\label{subsec:dynamicalmass}

Dynamical mass is estimated from the measured stellar velocity dispersion within the effective radius (Section \ref{subsec:ppxf}) and the semi-major-axis effective radii at rest-frame $0.5{\rm \mu m}$ (Section \ref{subsec:morph}). We used the virial estimator with the S\'ersic-index-dependent coefficient from \citet{cappellari_2006}:
\begin{eqnarray}
    M_{\rm dyn} &=& \beta(n)\frac{\sigma_{\star,e}^2 R_{\rm e, 0.5\mu m,smj}}{G} \\
    \beta (n) &=& 8.87-0.831n+0.0241n^2,
\end{eqnarray}
where $n$ is the S\'ersic index, $\sigma_{\star,e}$ is the stellar velocity dispersion within the effective radius, and $G$ is the gravitational constant. As in the original paper \citep{cappellari_2006}, the dynamical mass is defined as the product of the virial mass-to-light ratio and total luminosity. We propagated the uncertainties in both $\sigma_{\star,e}$ and $R_{\rm e,0.5\mu m\, smj}$ into the dynamical mass uncertainties.

We also considered another formulation for dynamical mass from \citet{vanderwel_2022}, which is as follows:
\begin{eqnarray}
    M_{\rm dyn} &=& K(q)\beta(n)\frac{\sigma_{\star,e}^2 R_{\rm e, 0.5\mu m,smj}}{G} \\
    K(q) &=& \left(0.87+0.38e^{-3.78(1-q)}\right)^2.
\end{eqnarray}
\citet{vanderwel_2022} calibrated their estimator against twice the Jeans model mass enclosed within a sphere whose radius equals the semi-major-axis effective radius. This formulation includes a factor $K(q)$ to account for structural non-homology and projection effects, with $q$ as the projected minor-to-major axis ratio. For each galaxy, we adopted the Sérsic index and axis ratio measured in the filter whose observed-frame effective wavelength is closest to $0.5(1+z_{\rm spec})\,\mu\mathrm{m}$. Dynamical masses from the formulation of \citet{vanderwel_2022} are lower than those from \citet{cappellari_2006} by approximately 5\% on median in the case of our sample. We used both estimators to assess the sensitivity of our results to the adopted formulation. We note that the stellar rotation can affect the observed stellar velocity dispersion and, hence, the dynamical mass, which is discussed in Section \ref{subsec:rotation}. 

\section{Dynamical properties of quiescent galaxies up to $z\sim5$}
\label{sec:result}

\begin{figure*}
    \centering
    \includegraphics[width=1\linewidth]{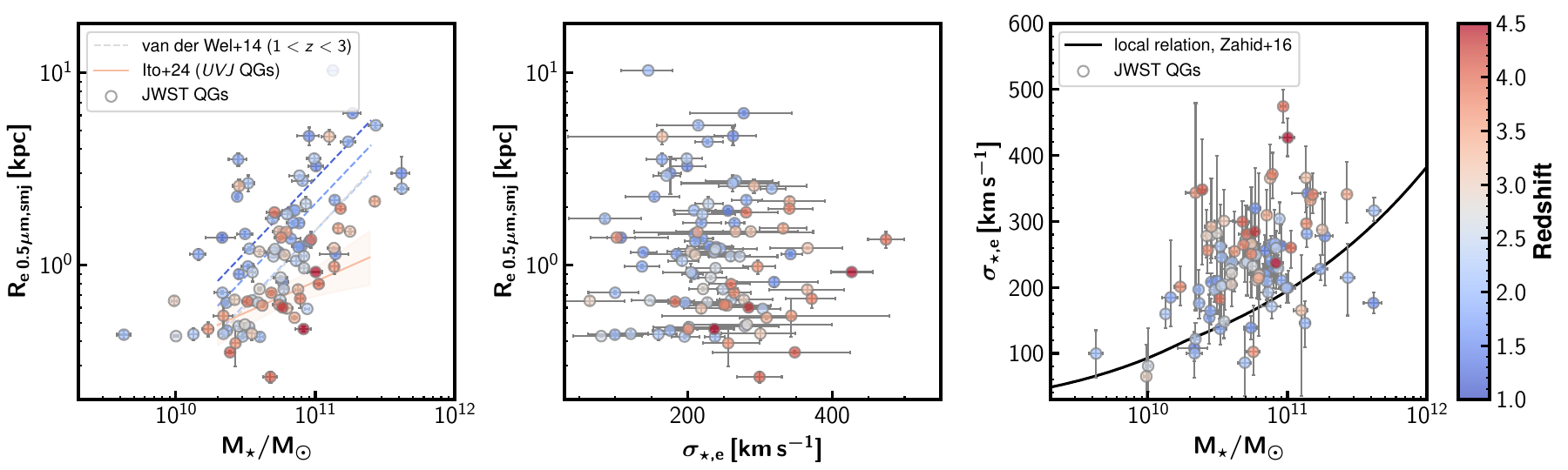}
    \caption{Relation between effective radius and stellar mass (left), effective radius and stellar velocity dispersion (middle), and stellar velocity dispersion and stellar mass (right) for our sample. Markers are colored by redshift. The left panel includes the size--stellar mass relations from the literature \citep[][]{vanderwel_2014, ito_2024}, and the right panel includes the local stellar velocity dispersion--stellar mass relation from \citet{Zahid_2016}.}
    \label{fig:summary}
\end{figure*}

Figure \ref{fig:summary} summarizes the effective radii, stellar velocity dispersions, and stellar mass of the 96 quiescent galaxies in our sample. In the following subsections, we examine the relations among these quantities and their redshift evolution over $1<z<5$. 

\subsection{Stellar velocity dispersion--stellar mass relation}
\label{subsec:sigmamass}

We modeled the stellar velocity dispersion--stellar mass relation. In \citet{Zahid_2016}, the stellar velocity dispersion--stellar mass relation of galaxies at $z\sim0.1$ is modeled in the following analytical function:
\begin{equation}
    \sigma_{\star,e}(M_\star)/{\rm km\, s^{-1}} =
\begin{cases}
\sigma_b \left( \dfrac{M_\star}{M_b} \right)^{\alpha_1} & \text{for } M_\star \leq M_b \\[8pt]
\sigma_b \left( \dfrac{M_\star}{M_b} \right)^{\alpha_2} & \text{for } M_\star > M_b,
\end{cases}
\end{equation}
where $M_b$ is the break mass, $\sigma_b$ is the stellar velocity dispersion at $M_\star=M_b$, and $\alpha_1$ and $\alpha_2$ are the slopes below and above the break, respectively. To fit our measurements across the full redshift range simultaneously, we introduced a redshift-dependent normalization:

\begin{equation}
    \sigma_{\star,e}(M_\star, z) /{\rm km\, s^{-1}}=
\begin{cases}
\sigma_{b,z=0} (1+z)^{\,\beta} \left( \dfrac{M_\star}{M_b} \right)^{\alpha_1} & \text{for } M_\star \leq M_b \\[8pt]
\sigma_{b,z=0} (1+z)^{\,\beta} \left( \dfrac{M_\star}{M_b} \right)^{\alpha_2} & \text{for } M_\star > M_b.
\end{cases}
\label{eq:sigma}
\end{equation}
Here, $\sigma_{b,z=0}$ is the normalization at $M_\star=M_b$ and $z=0$, and $\beta$ describes its redshift evolution.

We adopted the break mass $M_b=10^{10.26}M_\odot$ reported by \citet{Zahid_2016}. 
Because our sample contains few galaxies below this mass (Figure \ref{fig:summary}), we restricted the fit to galaxies with $M_\star>10^{10.26}M_\odot$. The inhomogeneous sampling of our galaxies may also affect the inferred slope. We therefore fixed $\alpha_2=0.293$, the best-fit value for the SDSS galaxies in \citet{Zahid_2016}, and fitted only $\sigma_{b,z=0}$ and $\beta$. 

We estimated the parameter uncertainties using 1000 bootstrap realizations. For each realization, we perturbed the measurements according to their uncertainties and resampled the galaxies with replacement and then performed a Markov chain Monte Carlo (MCMC) analysis to infer the posterior distribution of $\sigma_{b,z=0}$ and $\beta$. We combined the posterior samples from all 1000 realizations, assigning equal weight to each realization, and used the resulting distribution to estimate the parameter uncertainties.

\begin{figure*}[h]
    \centering
    \includegraphics[width=1\linewidth]{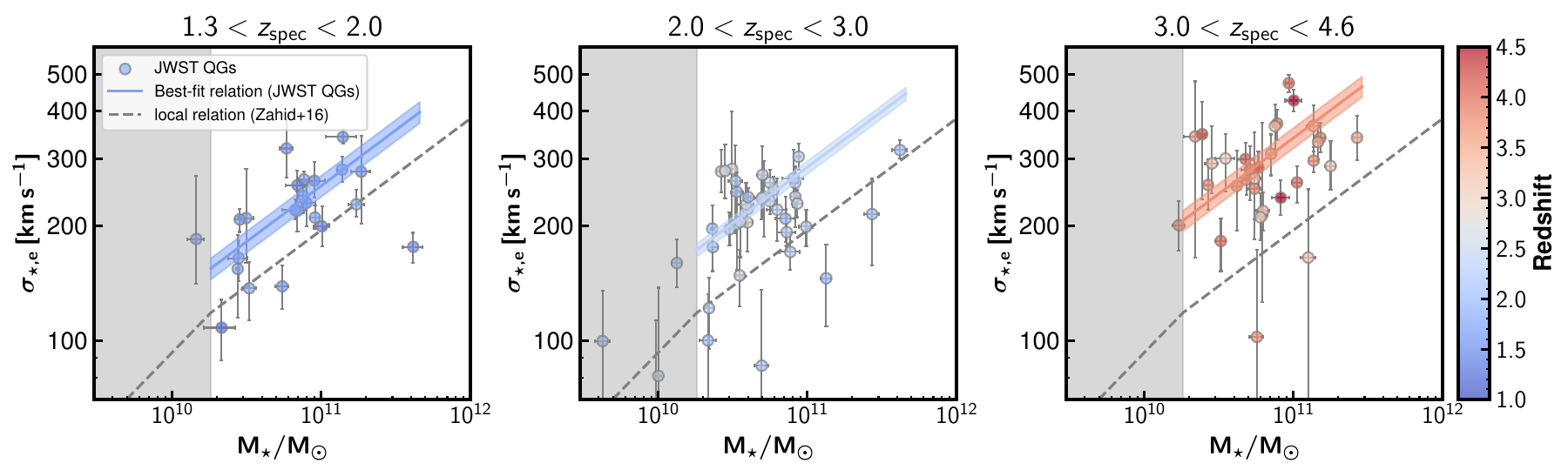}
    \caption{Stellar velocity dispersion--stellar mass relation of our sample at $1.3<z<2$ (left), $2<z<3$ (middle), and $3<z<4.6$ (right). The colored solid lines and shaded regions show the best-fit model and its $1\sigma$ uncertainty, respectively, whose break and the slope are fixed at the local relation. The gray dashed line shows the local relation from \citet{Zahid_2016}. The gray shaded region marks the stellar mass range excluded from the fit because of the small number of galaxies and potential break of the relation reported in the local Universe. }
    \label{fig:msigma_redshift}
\end{figure*}

\begin{figure}[h]
    \centering
    \includegraphics[width=1.0\linewidth]{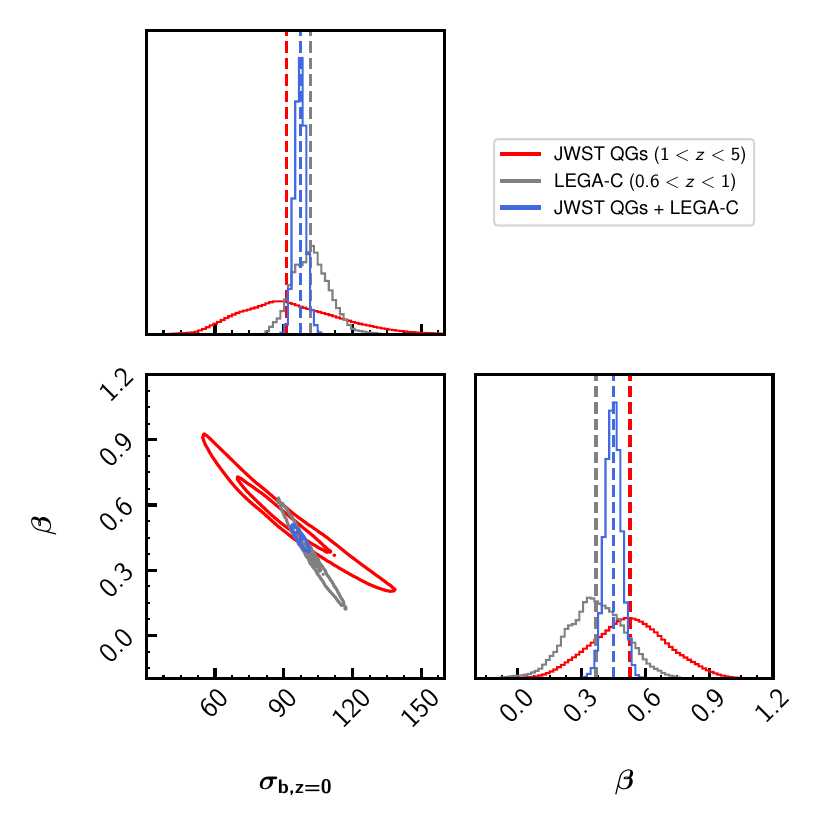}
    \caption{Corner plot of the combined posterior distribution of the parameters $\beta$ (redshift evolution factor) and $\sigma_{b,z=0}$ (normalization at $M_\star=M_b$ and at $z=0$). The red, gray, and blue lines correspond to the case of the sample of this study, quiescent galaxies at $0.6<z<1$ from the LEGA-C survey, and the two samples combined, respectively. Contours indicate the areas that enclose $68.2\%$ and $95.4\%$ of the probability distributions. The vertical dashed lines in each color at the histograms correspond to the median value of each posterior distribution.}
    \label{fig:msigma_corner}
\end{figure}

For illustration, Figure \ref{fig:msigma_redshift} shows the stellar velocity dispersion--stellar mass relation in three redshift bins: $1.3<z<2$, $2<z<3$, and $3<z<4.6$. The fitted relation evolves toward higher stellar velocity dispersions at higher redshift. The best-fit relation is
\begin{equation}
    \sigma_{\star,e}(M_\star,z)/{\rm km\, s^{-1}}
    =
    91_{-20}^{+24}
    (1+z)^{0.53\pm0.18}
    \left(\frac{M_\star}{10^{10.26}M_\odot}\right)^{0.293}.
\end{equation}
The posterior distributions of the fitted parameters are shown in Figure \ref{fig:msigma_corner}. In particular, $\beta$ differs from zero at approximately $3\sigma$ under the adopted model. These results indicate that quiescent galaxies at higher redshift have higher stellar velocity dispersions at fixed stellar mass over $1<z<5$. 

We also checked whether this redshift evolution is consistent with what is observed at lower redshift. Here, we took the LEGA-C DR3 sample \citep{vanderWel_2021} and modeled the stellar velocity dispersion--stellar mass relation of quiescent galaxies at $z\sim1$. Using stellar mass and SFR determined in \citet{deGraaff_2021}, we select quiescent galaxies as those with their ${\rm sSFR}$ more than 1dex below the SFMS of \citet{schreiber_2015}. We excluded sources flagged by \texttt{FLAG\_MORPH} or \texttt{FLAG\_SPEC} shown in the catalog and applied the same mass threshold, $M_\star>10^{10.26}M_\odot$, as for our JWST sample. The resulting sample contains 764 quiescent galaxies at $0.6018<z<1.0324$. We applied the same fitting and uncertainty estimation procedure to the LEGA-C quiescent galaxies. The resulting posterior distribution of $\sigma_{b,z=0}$ and $\beta$ is shown in Figure \ref{fig:msigma_corner}. The parameter estimates are consistent with those obtained from our JWST sample, indicating that the evolution inferred at $1<z<5$ is compatible with that inferred from those at $0.6<z<1.0$. Fitting the combined JWST and LEGA-C samples also yields results consistent with those from our JWST sample alone. The fitted relations and parameter values for all three cases are summarized in Appendix \ref{app:summary_msigma}.

We also estimated the intrinsic scatter in $\log\sigma_\star$ about the stellar velocity dispersion--stellar mass relation by subtracting the measurement variance from the observed variance:
\begin{equation}
    \sigma_{\log\sigma_\star,\mathrm{int}}
    =
    \left(
        \sigma_{\log\sigma_\star,\mathrm{obs}}^2
        -
        \sigma_{\log\sigma_\star,\mathrm{err}}^2
    \right)^{1/2}.
\end{equation}
Here, $\sigma^2_{\rm \log{\sigma_\star},\ obs}$ is the variance of the residuals about the fitted relation in $\log{\sigma_\star}$, and $\sigma_{\log\sigma_\star,\mathrm{err}}^2$ is the mean squared measurement uncertainty in $\log\sigma_\star$. Using our JWST sample, we obtain $\sigma_{\rm \log{\sigma_\star},int}=0.098$\, dex, comparable to the value at $z<3$ in the literature\citep[$\sim0.08$ dex, ][]{Cannarozzo_2020}.

\subsection{Size--stellar mass relation}
\label{subsec:sizemass}
As shown in the left panel of Figure \ref{fig:summary}, our spectroscopically confirmed quiescent galaxies are consistent with the size--stellar mass relations derived for photometrically selected quiescent galaxies \citep[e.g.,][]{vanderwel_2014, Hamadouche_2022, ito_2024, Martorano_2024, Yang_2025}, within the intrinsic scatter of $\sim0.2$\, dex \citep[][]{vanderwel_2014, Scarpe_2026}. To quantify this agreement, we compared the measured effective radii with those predicted by the relation: $R_{\rm e, 0.5\mu m,smj} (M_\star,z) =  5.6(1+z)^{-1.48}(M_\star/(5\times10^{10}M_\odot))^{0.75}$, which adopts the redshift evolution of the normalization and the representative mass dependence reported by \citet{vanderwel_2014}. Although their analysis was restricted to $0<z<3$, a similar redshift evolution has been identified at $z>3$ in recent JWST studies \citep[][]{ito_2024, Yang_2025}. 

\begin{figure}[h]
    \centering
    \includegraphics[width=0.95\linewidth]{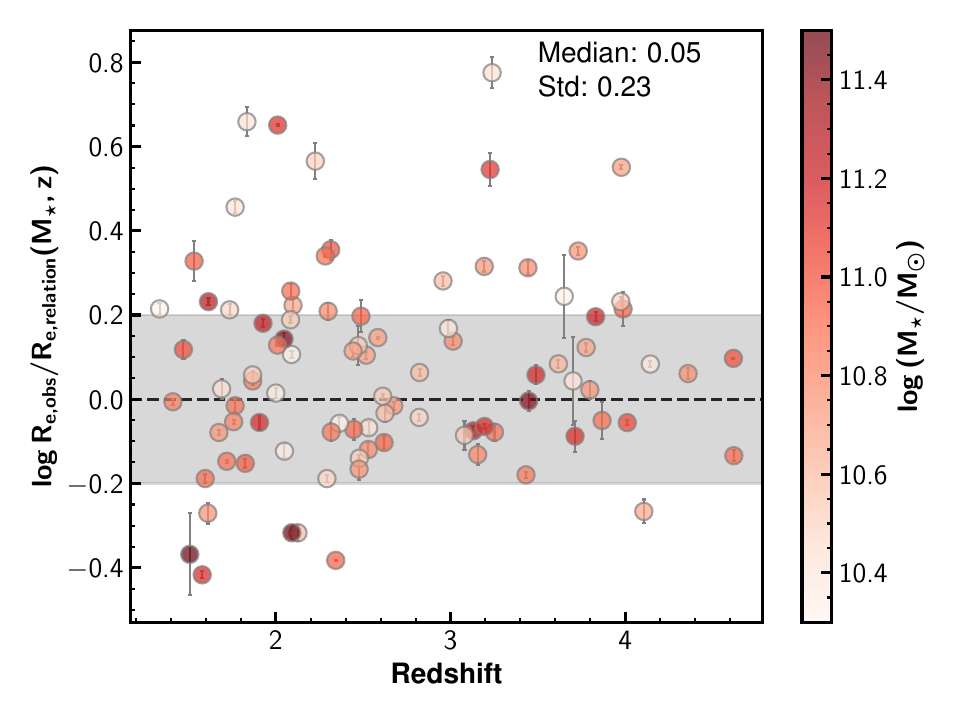}
    \caption{Logarithmic offsets between the measured effective radii and those expected from their redshift and stellar mass according to the size--stellar mass relation in the text. The markers are colored by their stellar mass. The gray hatched region corresponds to the intrinsic $1\sigma$ scatter ($\sim0.2$\ dex) of the size--stellar mass relation.}
    \label{fig:msize_diff}
\end{figure}

Figure \ref{fig:msize_diff} shows the logarithmic size offsets. We find a median offset of $0.05$\, dex with a standard deviation of $0.23$\, dex and no significant correlation between the offsets and redshift (Spearman's $\rho=0.07$ with $p=0.49$). These results indicate that the sizes of our JWST spectroscopic sample are consistent with the adopted size--stellar mass relation.

\begin{figure}[h]
    \centering
    \includegraphics[width=0.95\linewidth]{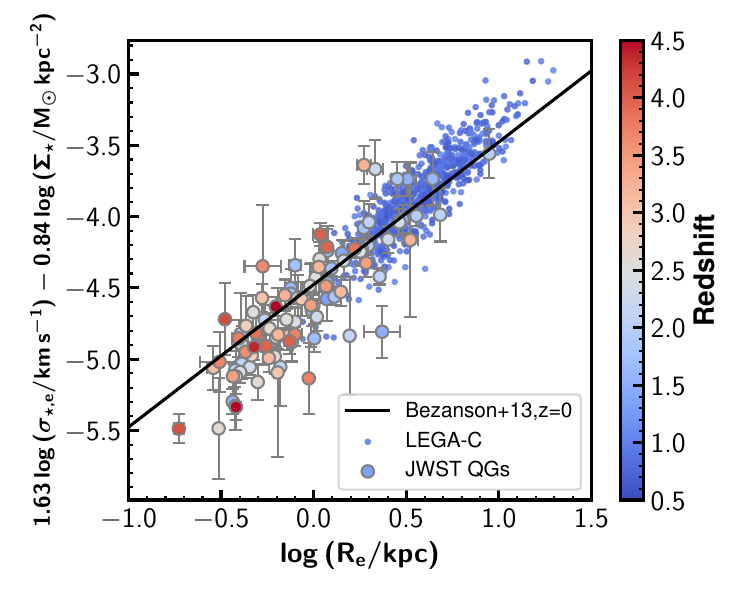}
    \caption{Mass fundamental plane of JWST quiescent galaxies at $1.3<z<4.6$ (large circles). They are colored by their redshift. Quiescent galaxies at $z\sim0.7$ from the LEGA-C survey are also shown as smaller dots. The relation at $z=0$ determined by \citet{Bezanson_2013} is shown with a black solid line.}
    \label{fig:MFP-all}
\end{figure}

\subsection{Mass fundamental plane}
\label{subsec:mfp}

Next, we examine whether our JWST quiescent galaxies lie on the mass fundamental plane (MFP) and whether its zero point evolves with redshift \citep[e.g.,][]{Hyde_2009, Bezanson_2013, Bezanson_2015, Zahid_2016_MFP, deGraaff_2021}. Following \citet{Bezanson_2013}, we express the MFP as
\begin{equation}
    \log{(R_e/{\rm kpc})} 
    = 
    \alpha\log{(\sigma_{\star, e}/{\rm km\, s^{-1})}}
    +
    \beta\log{(\Sigma_\star/ M_\odot\, {\rm kpc^{-2}})}
    +
    \gamma_z,
\end{equation}
where $\Sigma_\star\equiv M_\star/(2\pi R_e^2)$ is the stellar mass surface density. Here we use the circularized effective radius ($R_e\equiv\sqrt{q}R_{\rm e,0.5\mu m,  smj}$). We parameterize the redshift dependence of the zero point as $\gamma_z = \gamma+\delta\log{(1+z-0.063)}$, where $\gamma$ is the zero point at $z=0.063$, the mean redshift of the local reference sample used by \citet{Bezanson_2013}, and $\delta$ describes its redshift evolution. Due to the inhomogeneous nature of our sample, we fix the MFP slope to $\alpha=1.6287$, $\beta=-0.840$, as derived in \citet{Hyde_2009}, following the previous studies \citep[][]{deGraaff_2021, Bezanson_2013}. We assess the effect of this choice below. Figure \ref{fig:MFP-all} shows that our JWST quiescent galaxies at $1.3<z<4.6$ lie on the MFP at $z<2$, extending the distribution of LEGA-C quiescent galaxies toward smaller effective radii (see Section \ref{subsec:sizemass}).

We next conducted a fit of the MFP to our JWST quiescent galaxies sample with $\gamma$ and $\delta$ as free parameters. To consider the effect of the inhomogeneous sampling in our sample, the uncertainty of the best-fit parameters is determined by the bootstrapping method, i.e., repeating the fitting 1000 times after resampling the sample, allowing duplication. We also accounted for measurement uncertainties by perturbing the measured quantities according to their uncertainties before resampling. We fitted each realization using MCMC and combined the resulting posterior distributions to estimate the parameters and their uncertainties.

\begin{figure*}[h]
    \centering
    \includegraphics[width=0.95\linewidth]{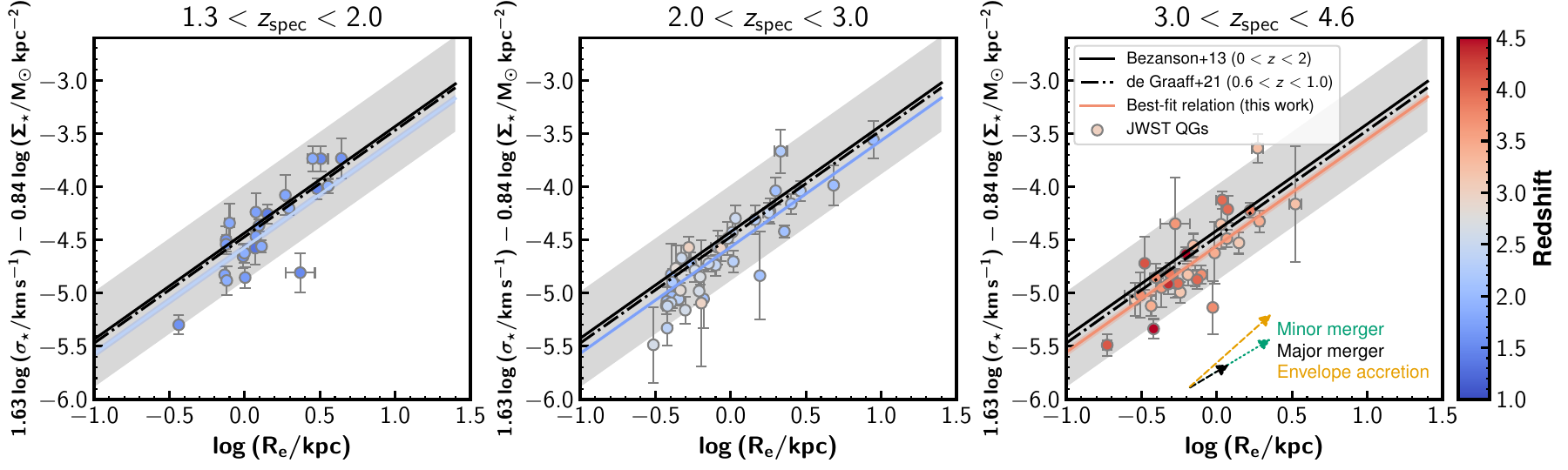}
    \caption{Mass fundamental plane of JWST quiescent galaxies in three redshift bins: $1.3<z<2.0$, $2.0<z<3.0$, and $3.0<z<4.6$. The colored solid lines show the best-fit MFP obtained from our full sample, evaluated at the median redshift of the galaxies in each panel. The relation from \citet{Bezanson_2013} in the case of the median redshift of the sample in each panel is shown with a black solid line. The gray hatched region corresponds to the $1\sigma$ uncertainty of them due to the $1\sigma$ uncertainty of their $\gamma$. The dashed line corresponds to the best fit of the MFP of LEGA-C quiescent galaxies in \citet{deGraaff_2021}. Three arrows in the right panel correspond to the expected growth vector due to major merger, minor merger, and envelope accretion based on toy models described in Section \ref{subsec:drivers}.}
    \label{fig:MFP-redshift}
\end{figure*}

\begin{figure}
    \centering
    \includegraphics[width=0.9\linewidth]{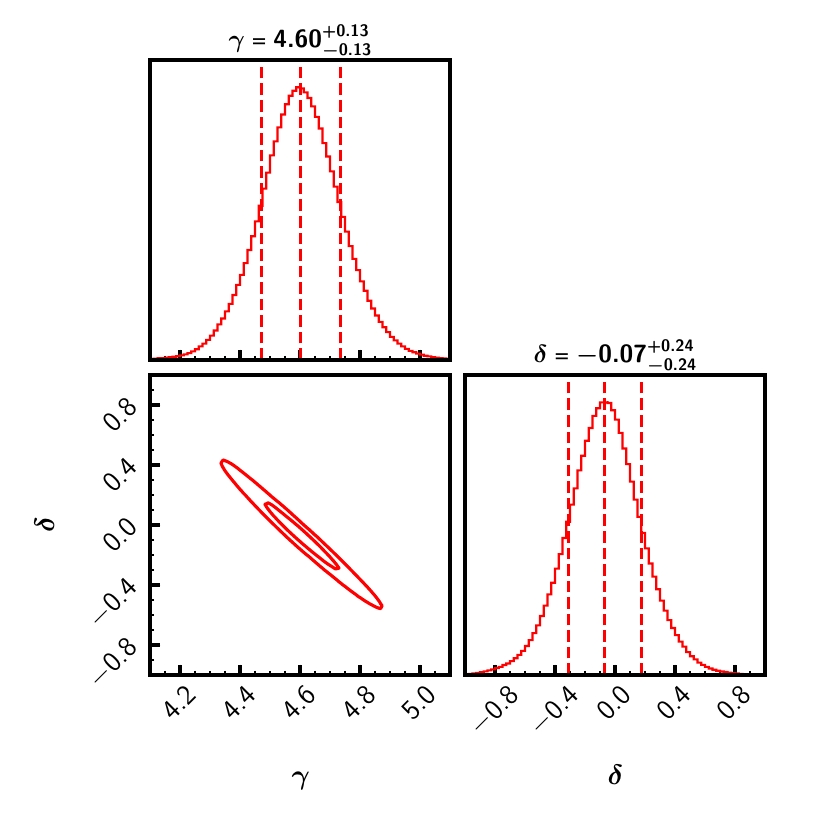}
    \caption{Posterior distribution of
    the parameters $\delta$ (redshift evolution factor of the normalization of the MFP) and $\gamma$ (zero point of the MFP) from our sample. Contours indicate the areas that enclose $68.2\%$ and $95.4\%$ of the probability distributions.}
    \label{fig:MFP-corner}
\end{figure}

Figure \ref{fig:MFP-redshift} shows the best-fit MFP from our sample in three different redshift bins. At any redshift bin, our relation is broadly consistent with those determined by quiescent galaxies at lower redshift \citep{Bezanson_2013, deGraaff_2021}. The combined posterior distribution of $\gamma$ and $\delta$ is shown in Figure \ref{fig:MFP-corner}. We find no significant redshift evolution in the MFP zero point, with $\delta=-0.07_{-0.24}^{+0.24}$. As an additional test, we define a quantity that traces the zero point of the MFP:
\begin{equation}
    Q_{\rm MFP}
    \equiv
    \alpha\log{(\sigma_{\star, e}/{\rm km\, s^{-1})}}
    +
    \beta\log{(\Sigma_\star/ M_\odot\, {\rm kpc^{-2}})}
    -
    \log\left(R_e/{\mathrm{kpc}}\right).
\end{equation}
For galaxies lying on the MFP, this quantity equals $-\gamma_z$. We therefore examine whether $Q_{\rm MFP}$ correlates with redshift. We found that a Spearman's rank correlation test reveals no significant correlation between $Q_{\rm MFP}$ and redshift ($\rho=0.009$, $p=0.93$), further supporting the absence of detectable evolution in the zero point over the redshift range of our sample. These trends are in line with \citet{Bezanson_2013}, which reports the insignificant redshift evolution of the MFP between $z\sim2$ and $z\sim0$. The zero point from their fitting $\gamma=4.475 \pm 0.448$ is consistent with that from our fitting ($\gamma=4.60\pm0.13$).

We note, however, that the distribution of our galaxies in the edge-on projection of the MFP appears tilted relative to the one-to-one relation defined by the adopted slopes taken from \citet{Hyde_2009}, particularly at smaller effective radii (Figure \ref{fig:MFP-all}). Spearman's rank correlation test between $\log{(R_e/{\rm kpc})}$ and $Q_{\rm MFP}$ suggests the moderate but significant correlation  ($\rho=0.27$ with Spearman's $p=0.01$). Such a tilt is also reported for LEGA-C galaxies in \citet{deGraaff_2021}, which argues this is due to the different methodology. If we use the best-fit $\alpha$ and $\beta$ obtained from LEGA-C quiescent galaxies at $0.65<z<0.75$  \citep{deGraaff_2021}, this offset disappears, as seen in the insignificant correlation from Spearman's rank correlation test ($\rho=-0.09$, $p=0.35$). However, as \citet{deGraaff_2021} chose to use the values from \citet{Hyde_2009} because of the possible incompleteness in the LEGA-C sample, we also keep using them, as our sample is not complete either. The insignificant redshift evolution is also seen in the case of using the best-fit $\alpha$ and $\beta$ from the LEGA-C sample.

\subsection{Dynamical constraints on the initial mass function}
\label{subsec:IMF}
\begin{figure}
    \centering
    \includegraphics[width=1\linewidth]{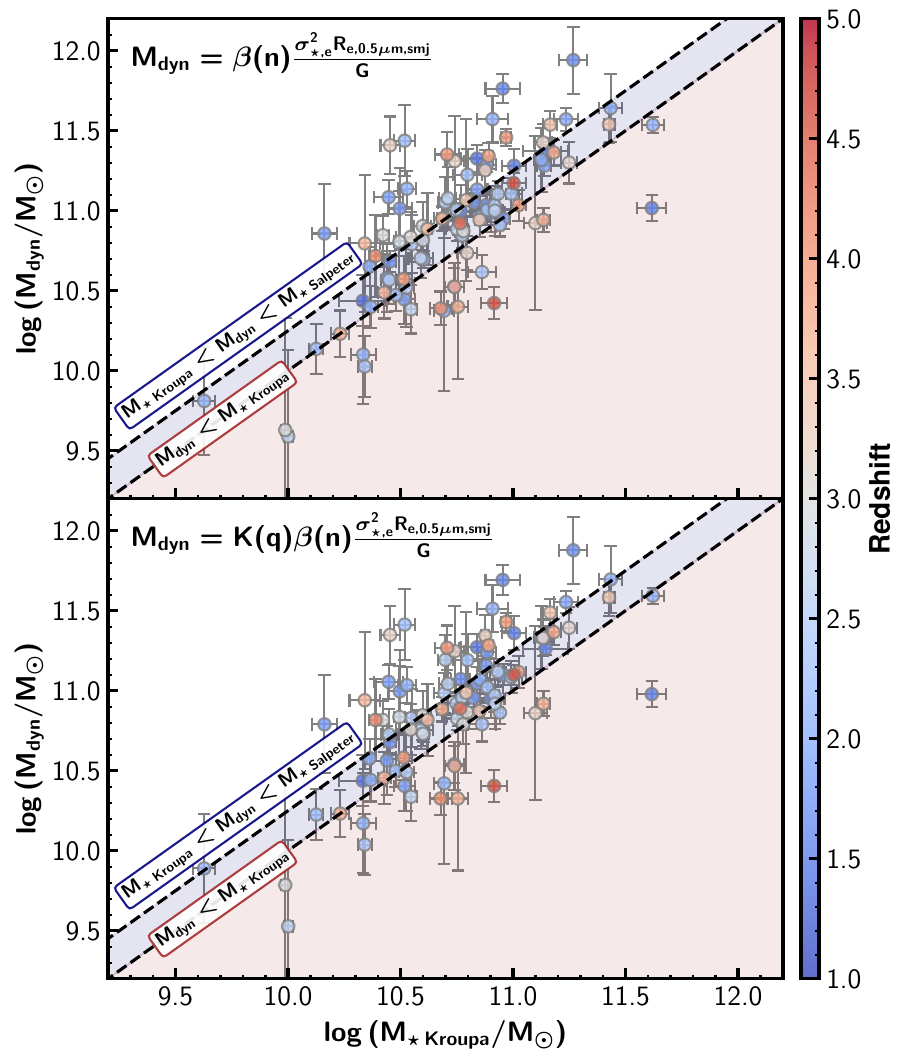}
    \caption{Top panel: Relation between dynamical mass and stellar mass. Markers are colored by their redshift. Dynamical mass is estimated by the formulation in \citet{cappellari_2006}. If sources are located in the blue hatched region, it means that stellar mass will be estimated to be too massive compared to dynamical mass in the case of the Salpeter IMF. Similarly, if sources are located in the brown hatched region, it means that stellar mass will be estimated to be too massive in the case of the Kroupa IMF. Bottom panel: Same figure, but using the dynamical mass estimated by the formulation in \citet{vanderwel_2022}.}
    \label{fig:MdynMstar}
\end{figure}

Figure \ref{fig:MdynMstar} shows the relation between dynamical mass estimated in Section \ref{subsec:dynamicalmass} and stellar mass of our sample. We see a strong positive correlation between them, which shows $\rho=0.72$ and $0.73$ with Spearman's $p<0.01$ in the case of dynamical mass based on the formulation of \citet{cappellari_2006} and \citet{vanderwel_2022}, respectively. The relation nevertheless shows scatter. In particular, no matter which formulation is used for dynamical mass measurements, 10 sources ($10\%$) have smaller dynamical mass than stellar mass, even if their $1\sigma$ uncertainty is considered. Considering that the dynamical mass includes not only stellar mass but also mass from other components (for example, gas and dark matter), this discrepancy may indicate overestimated stellar mass.

One possible explanation for this discrepancy is a difference between the actual IMF and the IMF assumed in the stellar mass estimates \citep[][]{mendel_2020, esdaile_2021, forrest_2022, kriek_2024}. The shape of the IMF affects the stellar mass-to-light ratio: a more bottom-heavy IMF yields a higher mass-to-light ratio and hence a higher stellar mass at a given luminosity. Since our stellar mass estimates assume a Kroupa IMF, sources with dynamical masses smaller than their stellar masses may favor a lower stellar mass-to-light ratio than that inferred assuming a Kroupa IMF. Adopting the conversion of \citet{Madau_2014}, a Salpeter IMF yields stellar masses approximately $0.18$\, dex higher than a Kroupa IMF. For 25 sources, the upper $1\sigma$ bounds on $\log_{10}(M_{\rm dyn}/M_\star)$ lie below $0.18$ in the case of the formulation of \citet{cappellari_2006}. In the case of the formulation of \citet{vanderwel_2022}, the number slightly drops to 23 sources. These sources may therefore favor a lower stellar mass-to-light ratio than that inferred assuming a Salpeter IMF. The mean logarithmic dynamical-to-stellar mass ratio of our sample is $\log{(M_{\rm dyn}/M_\star)}=0.17$ and $0.18$ in the case of \citet{cappellari_2006} and \citet{vanderwel_2022} formulations; thus the assumption of a Kroupa IMF in this study does not contradict the observed dynamical masses on average. As \citet[][]{Cheng_2026} recently report measurements on the steep bottom-end slope of the IMF of galaxies at $z\sim0.7$, the deep NIRSpec observation for our sample targeting gravity-sensitive features in the rest-frame near-infrared will enable us to directly constrain the bottom-end slope of the IMF and examine the above trend more directly.

Several caveats apply to this interpretation. First of all, the potential contribution of the unresolved rotational velocity can bias the estimated dynamical mass higher than the intrinsic value \citep[e.g.,][]{Toft_2017}; we discuss this point in Section \ref{subsec:rotation}. Stellar mass estimates are also subject to systematic uncertainties associated with the SED-fitting code and the adopted stellar population assumptions even at fixed IMF \citep[][]{Leja_2019b, Pacifici_2023}.

\section{Discussion}
\label{sec:discussion}
The main results of this study are that (1) we found a significant redshift evolution of the stellar velocity dispersion--stellar mass relation for quiescent galaxies at $z\sim1-5$ (Section \ref{subsec:sigmamass}), yet (2) these systems lie on the same mass fundamental plane at any redshift (Section \ref{subsec:mfp}). In this section, we examine the possible contribution of the stellar rotation to results (Section \ref{subsec:rotation}), compare our results to other observational and theoretical studies (Section \ref{subsec:comp_lit}), and discuss what the drivers of dynamical evolution of quiescent galaxies are (Section \ref{subsec:drivers}).

\subsection{Potential effect from the stellar rotation}\label{subsec:rotation}
An evolving contribution from unresolved stellar rotation could affect the inferred redshift evolution of the stellar velocity dispersion--stellar mass relation. Stellar rotation has been detected in several high-redshift quiescent galaxies \citep[][]{Toft_2017, d'eugenio_2023, Slob_2025, Forrest_2026, Pascalau_2026}. Our stellar velocity dispersions are measured from spatially integrated spectra and may therefore include unresolved rotational broadening, which we do not separate from random stellar motions.
Here, we examine its potential contribution by deriving the stellar velocity dispersion--stellar mass relation of the subsample with high axis ratio ($q>0.8$, 23 sources in total) and low axis ratio ($q<0.6$, 37 sources in total). 
In disk-like systems, lower projected axis ratios generally correspond to larger inclinations, for which rotational broadening can be more prominent. On the contrary, higher axis ratio sources are less likely to be affected by rotation broadening. Comparing these subsamples allows us to test whether the observed redshift evolution persists in galaxies expected to have a smaller contribution from unresolved rotation, and thus to assess whether rotational broadening could be responsible for the evolution inferred from the full sample.
 
The obtained best-fit parameters for both subsamples are consistent with those for the full sample presented in Section \ref{subsec:sigmamass} (see also Appendix \ref{app:rotation} for the posterior distribution of parameters). 
The best-fitting redshift exponents are positive $\beta=0.37_{-0.24}^{+0.29}$ for the $q>0.8$ subsample and $\beta=0.35_{-0.14}^{+0.16}$ for the $q<0.6$ subsample, and consistent with the full-sample result, although the subsamples alone provide only a weak constraint on the evolution. 
The normalization, $\sigma_{b,z=0}$, is $26_{-33}^{+83}\%$ higher for sources with $q<0.6$ than for sources with $q>0.8$, but this difference is consistent with zero within $1\sigma$. Taken together, these axis-ratio comparisons provide no statistically significant evidence that rotational broadening drives the observed redshift evolution, although its exact contribution to that evolution remains uncertain.

We next examined whether the MFP residuals and dynamical-to-stellar mass ratios depend on projected axis ratio. As shown in Appendix \ref{app:rotation}, sources with $q>0.8$ are not located in a different location from those with $q<0.6$ and the full sample in the MFP. Also, neither subsample has significant redshift evolution in the location in the MFP, according to Spearman's rank-correlation test between $Q_{\rm MFP}$ and redshift. Dynamical masses are found to depend on the axis ratio, depending on the formulation. In the case of using the formulation in \citet{vanderwel_2022}, which includes an empirical correction for intrinsic shape and projection effects, we find no significant difference in the dynamical-to-stellar mass ratio between the two samples, whereas the ratio of sources with $q<0.6$ is $\sim0.2$ dex higher than that of sources with $q>0.8$ in the case using the formulation in \citet{cappellari_2006}. 

To summarize these tests, low- and high-axis-ratio subsamples have the stellar velocity dispersion--stellar mass relation consistent with that from the full sample. These results do not provide statistically significant evidence that stellar rotation drives its observed redshift evolution. Also, the insignificant redshift evolution of the MFP is seen in both samples. The axis-ratio dependence of the dynamical-to-stellar mass ratios is sensitive to the adopted virial estimator. For the following discussion, we adopt the stellar velocity dispersion--stellar mass relation derived from the full sample in Section \ref{subsec:sigmamass} as our fiducial empirical relation.

\subsection{Redshift evolution of dynamical properties of quiescent galaxies at $1<z<5$}
\label{subsec:comp_lit}

We compare the redshift evolution of the stellar velocity dispersion--stellar mass relation and the MFP in our sample with previous observations and simulations. Our sample spans a wide redshift range, and all measurements are derived from NIRSpec spectroscopy and NIRCam imaging using a consistent methodology. Thus, the relative trends among the sample are less likely to be affected by differences in systematics, such as spatial and spectral resolution.

We first focus on the stellar velocity dispersion--stellar mass relation. Larger stellar velocity dispersions at higher redshift at fixed stellar mass are also reported in previous studies. For example, \citet{vandesande_2013} and \citet{Belli_2014a} report it up to $z\sim2$, and \citet{forrest_2022} does up to $z\sim3$. Our best-fit redshift evolution of the stellar velocity dispersion--stellar mass relation, $\sigma_{\star,e}\propto(1 + z)^{0.53\pm0.18}$, is consistent with that of stellar velocity dispersion in \citet{vandesande_2013}, which is $\sigma_{\star, e}(z) \propto (1 + z)^{0.49\pm0.08}$ for quiescent galaxies at $z<2$ at fixed dynamical mass. \citet{Cannarozzo_2020} also report $\sigma_\star (M_\star,z) \propto M_\star^{0.18}(1+z)^{0.48}$ for quiescent galaxies at $z<2.5$. Therefore, our results provide evidence that this trend continues to $z\sim5$.

On the other hand, some other studies do not find significant redshift evolution \citep[e.g.,][]{Zahid_2016, Damjanov_2022}. \citet{Zahid_2016} investigated galaxies at $0<z<0.7$, which are outside of the redshift coverage. Although they include literature measurements extending to $z=3.8$, the majority of galaxies used in \citet{Damjanov_2022} are also at $z<0.7$. Considering that our measurements are only at $1.3<z<4.6$, this discrepancy might mean that the redshift evolution of stellar velocity dispersion can be different at $z<0.7$ and $z>1$.  

Our finding of no significant redshift evolution in the location of the MFP of quiescent galaxies at $1<z<5$ is also consistent with the literature focusing on $0<z<2$ \citep[][]{Bezanson_2013, deGraaff_2021}. The tight mass fundamental plane is explained by the combination of the virial theorem and the relation between dynamical and stellar mass \citep[][]{Bezanson_2013}. These results indicate that the larger stellar velocity dispersion of quiescent galaxies at higher redshift is compensated by their smaller effective radii, as suggested not only by this work but also by other previous studies \citep[e.g.,][]{ito_2024, wright_2024, Yang_2025, Kawinwanichakij_2025, Haryana_2025, Ji_2026}, leading to them occupying the same mass fundamental plane, following the virial theorem. 

Our results support predictions in theoretical simulations. Higher stellar velocity dispersion at higher redshift at fixed stellar mass is predicted in the simulations. For example, \citet{Oser_2012} show that the redshift evolution of stellar velocity dispersion of simulated quiescent galaxies at $z\leq2$ follows $\sigma_\star\propto(1+z)^{0.44}$, consistent with our observational results. The existence of the tight fundamental plane at high redshift is also predicted in the simulations. \citet{Goyal_2025} show the existence of the MFP at high redshift in the Horizon Run 5 cosmological hydrodynamical simulation. They report no significant evolution in the MFP zero point for massive spheroids with $M_\star>1\times10^{11}M_\odot$ over $0.6\leq z\leq2.5$, although the plane coefficients are fitted independently at each redshift. \citet{Dolag_2025} also show the existence of the MFP up to $z\sim4$ in the Magneticum Pathfinder hydrodynamical cosmological simulation. They also show that the relation at $z\sim4$ deviates from the local relation, but argue that this is due to gas-rich star-forming sources, and quiescent galaxies at this redshift follow the local relation. Although it is technically challenging to estimate the stellar velocity dispersion of star-forming galaxies at high redshift due to their weak absorption lines, this highlights the importance of plotting star-forming galaxies also in the mass fundamental plane and examining this picture from observations to understand its universality. 

\subsection{What causes the redshift evolution of the dynamical scaling relation?}
\label{subsec:drivers}
Two phenomena are often raised as the cause of the redshift evolution of the dynamical scaling relations. One is mergers. Under the assumption of dissipationless mergers, the evolution of stellar mass, size, and stellar velocity dispersion is discussed via toy models \citep[e.g.,][]{Bezanson_2009}. 
Recently, \citet{Nipoti_2025} also examined ``envelope accretion'', i.e., the accretion of low-mass satellites onto the outskirts of galaxies. The second phenomenon is the progenitor bias. Since star-forming galaxies are larger toward the present Universe \citep[e.g.,][]{vanderwel_2014, Allen_2025}, more recently quenched galaxies, i.e., descendants of more recent star-forming galaxies, can be larger than older quiescent galaxies. As more of these larger galaxies are included in the sample, the mean size can increase at lower redshift, and the mean stellar velocity dispersion can decrease at fixed stellar mass under the virial theorem \citep[e.g.,][]{Carollo_2013}. Here, we examine whether each of them can solely explain our observed sample.

In this subsection, the following functions are used for the stellar velocity dispersion--stellar mass relation and size--stellar mass relation as a function of redshift. The former is from this work (Section \ref{subsec:sigmamass}), and the latter is taken from \citet{vanderwel_2014} (See Section \ref{subsec:sizemass}). 
\begin{eqnarray}
    \sigma_{\star, e} (M_\star, z )/{\rm km\, s^{-1}} = 91(1+z)^{0.53}(M_\star/10^{10.26}M_\odot)^{0.293} \label{eq:9}\\
    R_{\rm e,0.5\mu m, smj} (M_\odot,z)/{\rm kpc} = 5.6(1+z)^{-1.48}(M_\star/(5\times10^{10}M_\odot))^{0.75} \label{eq:10}
\end{eqnarray}

\subsubsection{Major and minor mergers}
\label{subsec:mergerscenario}
\begin{figure*}
    \centering
    \includegraphics[width=1.0\linewidth]{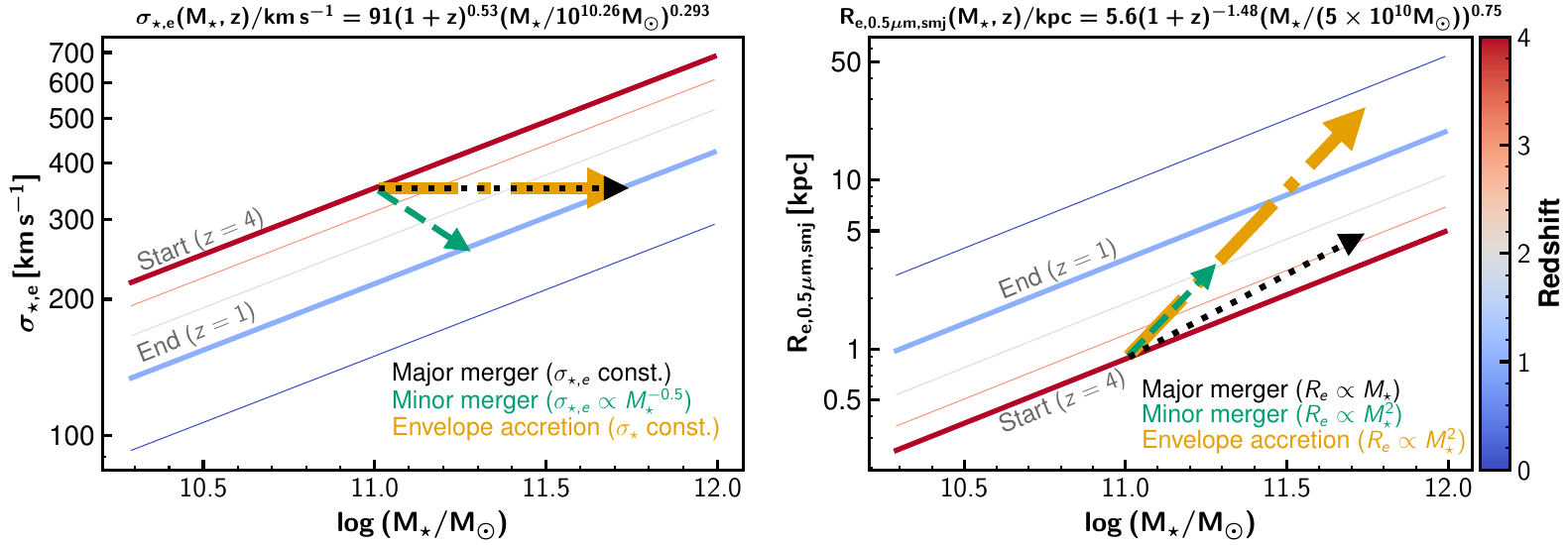}
    \caption{Left panel: Redshift evolution of the observed stellar velocity dispersion--stellar mass relation of quiescent galaxies constrained in this study. The lines from $z=4$ (red) to $z=0$ (blue) are shown. Right panel: Redshift evolution of the observed size--stellar mass relation of quiescent galaxies constrained in \citet{vanderwel_2014}. Colors of the lines are identical to the left panel. Black, and green arrows in both panels correspond to the expected growth vector from the toy model of \citet{Bezanson_2009}. Orange arrows corresponds to those from the toy model of envelope accretion of \citet{Nipoti_2025}. They start from $\log{(M_\star/M_\odot)}=11$ at $z=4$, and their lengths are determined to explain the observed evolution from $z=4$ to $z=1$ in the stellar velocity dispersion--stellar mass relation.}
    \label{fig:mergermodel}
\end{figure*}

We first examined whether major or minor mergers alone can explain the observed evolution of the dynamical scaling relations. We considered the two merger scenarios separately, although including both types of mergers does not change our conclusion. Following the previous works on evolution of morphological properties of quiescent galaxies \citep[e.g.,][]{kubo_2018}, we adopted the simple toy model of \citet{Bezanson_2009}, which describes dissipationless mergers. In this model, the size and stellar velocity dispersion follow the conservation of the kinematic energy as follows:
\begin{equation}
    \frac{1}{2}M_{1+2}\sigma_{1+2}^2 = \frac{1}{2}M_{1}\sigma_{1}^2+\frac{1}{2}M_{2}\sigma_{2}^2,
    \label{eq:merger_energy}
\end{equation}
where $M_{1}$ and $M_{2}$ are the masses of the galaxies merging, and $M_{1+2}$ is the mass of the galaxy after the merger, whereas $\sigma_{1}$ and $\sigma_{2}$ are the velocity dispersions of the galaxies merging, and $\sigma_{1+2}$ is that of the galaxy after the merger. 

For major mergers, the model assumes $M_1=M_2$ and $\sigma_1=\sigma_2$, yielding $\sigma_{1+2}=\sigma_1$. Combining this result with the virial scaling $\sigma^2\propto GM/r$, where $r$ denotes galaxy size, gives $r_{1+2}=2r_1$. 
For minor mergers, the model assumes $\sigma_1^2\gg\sigma_2^2$. Equation \ref{eq:merger_energy} then gives $\sigma_{1+2}/\sigma_1\approx(M_1/M_{1+2})^{1/2}$, and the same virial scaling yields $r_{1+2}/r_1\approx(M_{1+2}/M_1)^2$.

For a given number of mergers and an assumed mass ratio, these relations predict evolutionary vectors in the stellar velocity dispersion--stellar mass and size--stellar mass planes. We tested whether these vectors can reproduce the observed evolution of both scaling relations from $z=4$ to $z=1$, which is the redshift range determined self-consistently by our sample. We first determined the number of mergers required to reach the stellar velocity dispersion--stellar mass relation at $z=1$, starting from a galaxy on the corresponding relation at $z=4$ with $\log(M_\star/M_\odot)=11$. For the minor-merger scenario, we adopted a mass ratio of $M_1:M_2=10:1$ for each merger. We found that reaching the $z=1$ relation requires the equivalent of approximately 2.5 major mergers or 7 minor mergers. The expected growth vectors are shown in Figure \ref{fig:mergermodel}.

We then calculated the associated increases in stellar mass and effective radius. In the major-merger scenario, both quantities increase by approximately $0.75$\, dex. In the minor-merger scenario, stellar mass increases by $0.29$\, dex and effective radius by $0.58$\, dex. Neither scenario produces sufficient size growth to reach the observed size--stellar mass relation at $z=1$ (Figure \ref{fig:mergermodel}). At the final stellar masses predicted by the two scenarios, the required increases in effective radius are $1.16$\, dex for major mergers and $0.81$\, dex for minor mergers.

This calculation indicates that this toy model of major/minor mergers cannot simultaneously reproduce the observed stellar velocity dispersion--stellar mass relation and size--stellar mass relations. Although this discussion is limited to a simple toy model of dissipationless mergers under the assumption of virialization, the results suggest that mergers alone are unlikely to explain the redshift evolution of the dynamical scaling relations. 

\subsubsection{Envelope accretion}
\label{subsec:envelopeacc}
We also consider the scenario of envelope accretion, using the model described in \citet[][]{Nipoti_2025}. They consider mergers with satellites less than one tenth as massive as the central galaxy and explore a scenario in which the accreted material forms a diffuse, extended envelope around the central galaxy. They argued that the envelope accretion changes the size following $r\propto M_\star^2$, whereas it does not change the stellar velocity dispersion. As in Section \ref{subsec:mergerscenario}, we examined whether this vector can solely explain the redshift evolution of the stellar velocity dispersion-- stellar mass and size--stellar mass relation from $z=4$ to $z=1$. We first determined the stellar mass growth required to explain the redshift evolution of the stellar velocity dispersion--stellar mass relation and then estimated the corresponding size growth. We again started from a galaxy on the scaling relations at $z=4$ with $\log(M_\star/M_\odot)=11$.

Figure \ref{fig:mergermodel} shows the growth vector expected from envelope accretion alone. In this scenario, 
between $z=4$ and $z=1$ the stellar mass increases by $0.75$\, dex and the size by $1.5$\, dex. This overshoots the observed size at $z=1$, thus envelope accretion alone is unlikely to explain the redshift evolution of the dynamical scaling relation.

\subsubsection{Progenitor bias}
First, using the light weighted average stellar age of the sample constrained from \textsc{pPXF} fitting (Section \ref{subsec:ppxf}), we examined whether there is any hint of observational evidence of progenitor bias, i.e., larger sizes and smaller stellar velocity dispersion for younger quiescent galaxies. 
We divide the sample into two subsamples: an old sample with formation redshift $z_\mathrm{form}>4$ and a young sample with formation redshift $z_\mathrm{form}<4$. Here, the formation redshift is derived from the observed redshift and the stellar age. After excluding six galaxies with $\log{(M_\star/M_\odot)}<10.26$, which were not used to fit the stellar velocity dispersion--stellar mass relation in Section~\ref{subsec:sigmamass}, the old and young samples contain 62 and 28 galaxies, respectively.  By selection, all galaxies at $z_{\rm spec}>3$ are included in the old sample; thus, galaxies at $z>3$ are not used in the following calculation. We note that the following results do not change even if we focus on a narrower redshift range where both old and young galaxies exist in our sample (e.g., $1.5<z<2.5$).  As Figure \ref{fig:zform-size} in Appendix \ref{app:zform_dependence} shows, we did not find a statistically significant difference between the two samples in the stellar velocity dispersion--stellar mass relation, whereas tentatively the young sample has a $0.1 \pm 0.05$ dex larger size than those expected from the size--stellar mass relation and the old sample has no offset from the relation. This is in line with previous studies reporting that larger galaxies tend to have younger stellar populations and suggest the existence of the progenitor bias \citep[e.g.,][]{Wu_2018}. A larger sample is required to obtain a robust conclusion at this redshift.  

\begin{figure*}
    \centering
    \includegraphics[width=0.9\linewidth]{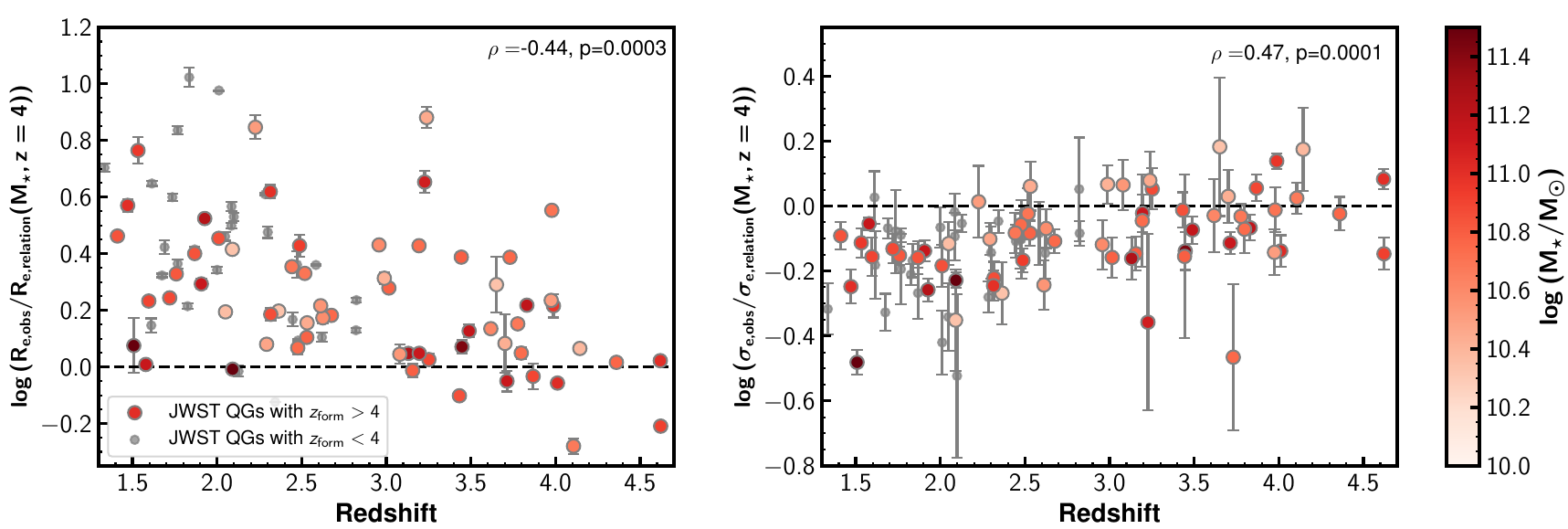}
    \caption{Left panel: Ratio of the observed effective radius and the expected value given their stellar mass from the size--stellar mass relation (Equation \ref{eq:10}) at $z=4$. They are colored by their stellar mass. The correlation between them and the $p$-value from Spearman's rank correlation test are shown in the panel. Right panel: Ratio of the observed stellar velocity dispersion and the expected value given their stellar mass from the stellar velocity dispersion--stellar mass relation (Equation \ref{eq:9}) at $z=4$. }
    \label{fig:progenitor-bias}
\end{figure*}

Finally, we test whether the progenitor bias alone can explain the observed redshift evolution. If it can, old galaxies at lower redshift should still follow the same scaling relations observed at high redshift. Figure \ref{fig:progenitor-bias} shows, for the old sample only ($z_\mathrm{form} > 4$), the ratio of the observed size (and stellar velocity dispersion) to that expected from scaling relations at $z=4$. Under this hypothesis, the ratio should remain close to unity at lower redshift. Instead, we find a significant negative correlation between the ratio of size and redshift (Spearman's $\rho=-0.44$, $p=3\times10^{-4}$) and a significant positive correlation between the ratio of stellar velocity dispersion and redshift (Spearman's $\rho=0.47$, $p=10^{-4}$). This means old galaxies at lower redshift are larger and have lower velocity dispersions than predicted from scaling relations. Thus, although most of their stars formed at $z > 4$, these galaxies continue to evolve dynamically between $z=4$ and $z=1$, which progenitor bias alone cannot explain.

\subsubsection{Driver of the dynamical evolution}
The above discussion implies that neither major/minor mergers, envelope accretion, nor progenitor bias can individually explain the observed redshift evolution of dynamical scaling relations at $1<z<5$. This likely implies that multiple phenomena contribute to this redshift evolution. This is reasonable based on other observed properties of quiescent galaxies. The observed increase in the number density of quiescent galaxies toward the present Universe \citep[e.g.,][]{McLeod_2021,weaver_2022_smf,valentino_2023, Baker_2025b} supports the existence of newly quenched galaxies at $z\sim1-5$, implying that progenitor bias exists unless newly quenched galaxies have the same dynamical properties as the old quiescent galaxies. Simultaneously, there is evidence of mergers in quiescent galaxies, both major mergers \citep[e.g.,][]{schreiber_2018b,ito_2025b} and minor or mini mergers \citep[e.g.,][]{Newman_2012, Suess_2023, Binh_2025}. Also, \citet{Belli_2015} reports a consistent conclusion at lower redshift, arguing that progenitor bias is not able to explain the observed size evolution from $z\sim2$ to $z\sim0$. 

The discussion above considers only two-parameter scaling relations. However, the lack of redshift dependence in the zero-point of the MFP is also consistent with a scenario of a combination of major and minor mergers and progenitor bias. The evolutionary tracks in $M_\star$, $\sigma_\star$, and $r$ predicted by the merger toy models in Section \ref{subsec:mergerscenario} lie along the horizontal dimension of the MFP (Figure \ref{fig:MFP-redshift}), meaning that the growth through major and minor mergers does not move galaxies off the plane. In addition, star-forming galaxies at $z\sim1$ are reported to lie on the same MFP as quiescent galaxies \citep[e.g.,][]{deGraaff_2021}. If this holds at higher redshift, progenitor bias would not change the MFP, either. However, we note that the evolution track due to envelope accretion in Section \ref{subsec:envelopeacc} predicts a different slope from the MFP, meaning that it can move galaxies off the plane or increase the scatter of MFP.

The required number of mergers presented in Section \ref{subsec:mergerscenario} can be compared with studies on merger fraction. We extrapolated and integrated the major and minor merger rates of galaxies with $\log{(M_\star/M_\odot)}>11$ in \citet{Conselice_2022}, which is based on the observational pair counts at $1<z<3$, and obtained the expected number of major and minor mergers that each galaxy will experience during $1<z<4$ to be 0.9 and 1.8, respectively. These are fewer than the required number of mergers to solely explain the redshift evolution of scaling relations. This further supports the contribution of multiple phenomena to the redshift evolution. Also, the envelope accretion-only scenario requires a $0.75$\, dex increase in stellar mass due to mergers of satellites with less than one-tenth of the mass of centrals. This requires a larger number of mergers than the above estimates of the number of major/minor mergers. The future observational constraints of such mini-mergers will help us understand the contribution of envelope accretion in the dynamical evolution of quiescent galaxies.

Lastly, we note caveats for the discussion in this subsection. First, the measurements of scaling relations (i.e., stellar mass - stellar velocity dispersion relation and mass fundamental plane) rely on the assumption of the slopes measured in the local Universe. As implied by the discussion of the mass fundamental plane, the slope can be different in the distant Universe. A highly complete and large sample at high redshift is needed to determine the relations at high redshift more robustly. Second, although we have shown that we have not found statistically significant evidence that our results are affected by the potential contribution from the stellar rotation (Section \ref{subsec:rotation}), stellar rotation is likely to exist in quiescent galaxies at high redshift according to spatially resolved spectroscopy of quiescent galaxies at high redshift \citep[e.g.,][]{Toft_2017, Slob_2025, d'eugenio_2023, Newman_2026}. Spatially resolved spectroscopy is required to fully decompose the stellar velocity dispersion and rotational velocity and obtain the stellar velocity dispersion more precisely. 
    
\section{Summary}
\label{sec:summary}
We presented the dynamical properties of massive quiescent galaxies at $1<z<5$ using JWST NIRSpec spectroscopy and NIRCam imaging. Our sample consists of 96 quiescent galaxies from \citet{Ito_2026a}, large enough to constrain the redshift evolution of scaling relations up to $z\sim5$. With the measurements of effective radius from NIRCam imaging and stellar velocity dispersion from NIRSpec grating spectra, we obtain the following results:

\begin{itemize}
    \item The stellar velocity dispersion of quiescent galaxies is larger at higher redshift at fixed stellar mass on average. We modeled the stellar velocity dispersion as a function of stellar mass and redshift, obtaining the best-fit function as $\sigma_{\star,e}(M_\star,z)/{\rm km s^{-1}}=91_{-20}^{+24} (1+z)^{0.53_{-0.18}^{+0.18}}(M_\star/10^{10.26}M_\odot)^{0.293}$. This is based on galaxies at $1.3<z<4.6$, and found to be consistent with that determined at $0.6<z<1.0$ from the LEGA-C survey.
    \item Our spectroscopically confirmed quiescent galaxies are compact and consistent with the size--stellar mass relation determined by photometrically selected quiescent galaxies \citep[e.g.,][]{vanderwel_2014, ito_2024, Yang_2025}.
    \item Combining stellar mass, stellar velocity dispersion, and effective radius, we show that quiescent galaxies are located in the same mass fundamental plane at $1<z<5$, which is consistent with that at $z<2$ reported in previous studies \citep[e.g.,][]{Bezanson_2013, deGraaff_2021}. This study demonstrates that the universal mass fundamental plane remains valid out to $z\sim3-5$, extending the redshift range over which its universality has been established \citep[$z\sim0-2$, e.g.,][]{Bezanson_2013}.
    \item The stellar velocity dispersion and effective radius also provide the dynamical mass. We have found that dynamical mass and stellar mass are strongly correlated. The mean logarithmic dynamical-to-stellar mass ratio does not contradict the assumption of the Kroupa IMF in this study. However, $10$\% of the sample has dynamical mass lower than stellar mass. One of the explanations for this is that their stellar masses may favor a lower stellar mass-to-light ratio than that inferred under the assumption of the Kroupa IMF, suggesting a non-universal IMF of massive quiescent galaxies, as seen in the local Universe. 
    \item Comparing subsamples with high ($q > 0.8$) and low ($q < 0.6$) axis ratios, we find no statistically significant evidence in our sample that stellar rotation drives the redshift evolution of the stellar velocity dispersion--stellar mass relation, or that it affects the universality of the MFP.
    \item The universal mass fundamental plane suggests that quiescent galaxies at high redshift are likely evolving following the virial theorem, compensating for larger stellar velocity dispersion with more compact sizes. Based on the discussion of the toy model of the evolution of size and velocity dispersion due to mergers and stellar ages of galaxies, we conclude that it is likely that multiple phenomena, e.g., major/minor mergers, envelope accretion, and the progenitor bias, are needed to explain the observed evolution of the stellar velocity dispersion--stellar mass relation and size--stellar mass relation at $1<z<5$.   
\end{itemize}

This study shows that JWST now enables us to obtain the redshift evolution of dynamical properties of quiescent galaxies from 1 Gyr after the Big Bang. A detailed comparison of our results with theoretical models will provide insights into the dynamical evolution and its mechanism of early quiescent galaxies. Also, deep NIRSpec grating spectroscopy for recently reported quiescent galaxies at higher redshift \citep[e.g.,][]{deGraaff_2024,weibel_2025, Baker_2026} will enable us to examine the validity of the redshift evolution reported in this study. 

\begin{acknowledgements}
KI, FV, and PZ acknowledge support from the Independent Research Fund Denmark (DFF) under grant 3120-00043B. KI acknowledges Dr. Takafumi Tsukui for helpful discussions. This study was supported by JSPS KAKENHI Grant Number JP23K13141, JP25K07361, and JP25H00663. Some of the data products presented herein were retrieved from the DAWN JWST Archive (DJA). DJA is an initiative of the Cosmic Dawn Center, which is funded by the Danish National Research Foundation under grant DNRF140. 
\end{acknowledgements}

\bibliographystyle{aa} 
\bibliography{bib_deepdive} 

\begin{thebibliography}{104}
\expandafter\ifx\csname natexlab\endcsname\relax\def\natexlab#1{#1}\fi

\bibitem[{{Allen} {et~al.}(2025){Allen}, {Oesch}, {Toft}, {Matharu}, {McPartland}, {Weibel}, {Brammer}, {Bowler}, {Ito}, {Gottumukkala}, {Rizzo}, {Valentino}, {Varadaraj}, {Weaver}, \& {Whitaker}}]{Allen_2025}
{Allen}, N., {Oesch}, P.~A., {Toft}, S., {et~al.} 2025, \aap, 698, A30

\bibitem[{{Baker} {et~al.}(2026){Baker}, {Ito}, {Valentino}, {Zhu}, {Scarpe}, {Gottumukkala}, {Hjorth}, {Barrufet}, \& {Langeroodi}}]{Baker_2026}
{Baker}, W.~M., {Ito}, K., {Valentino}, F., {et~al.} 2026, \aap, 706, A91

\bibitem[{{Baker} {et~al.}(2024){Baker}, {Lim}, {D'Eugenio}, {Maiolino}, {Ji}, {Arribas}, {Bunker}, {Carniani}, {Charlot}, {de Graaff}, {Hainline}, {Looser}, {Lyu}, {Rinaldi}, {Robertson}, {Schaller}, {Schaye}, {Scholtz}, {Ubler}, {Williams}, {Willmer}, {Willott}, \& {Zhu}}]{baker_2024}
{Baker}, W.~M., {Lim}, S., {D'Eugenio}, F., {et~al.} 2024, arXiv e-prints, arXiv:2410.14773

\bibitem[{{Baker} {et~al.}(2025){Baker}, {Valentino}, {Lagos}, {Ito}, {Jespersen}, {Gottumukkala}, {Hjorth}, {Langeroodi}, \& {Sedgewick}}]{Baker_2025b}
{Baker}, W.~M., {Valentino}, F., {Lagos}, C. d.~P., {et~al.} 2025, arXiv e-prints, arXiv:2506.04119

\bibitem[{{Belli} {et~al.}(2014){Belli}, {Newman}, \& {Ellis}}]{Belli_2014a}
{Belli}, S., {Newman}, A.~B., \& {Ellis}, R.~S. 2014, \apj, 783, 117

\bibitem[{{Belli} {et~al.}(2015){Belli}, {Newman}, \& {Ellis}}]{Belli_2015}
{Belli}, S., {Newman}, A.~B., \& {Ellis}, R.~S. 2015, \apj, 799, 206

\bibitem[{{Belli} {et~al.}(2024){Belli}, {Park}, {Davies}, {Mendel}, {Johnson}, {Conroy}, {Benton}, {Bugiani}, {Emami}, {Leja}, {Li}, {Maheson}, {Mathews}, {Naidu}, {Nelson}, {Tacchella}, {Terrazas}, \& {Weinberger}}]{belli_2024}
{Belli}, S., {Park}, M., {Davies}, R.~L., {et~al.} 2024, \nat, 630, 54

\bibitem[{{Bezanson} {et~al.}(2015){Bezanson}, {Franx}, \& {van Dokkum}}]{Bezanson_2015}
{Bezanson}, R., {Franx}, M., \& {van Dokkum}, P.~G. 2015, \apj, 799, 148

\bibitem[{{Bezanson} {et~al.}(2009){Bezanson}, {van Dokkum}, {Tal}, {Marchesini}, {Kriek}, {Franx}, \& {Coppi}}]{Bezanson_2009}
{Bezanson}, R., {van Dokkum}, P.~G., {Tal}, T., {et~al.} 2009, \apj, 697, 1290

\bibitem[{{Bezanson} {et~al.}(2013){Bezanson}, {van Dokkum}, {van de Sande}, {Franx}, {Leja}, \& {Kriek}}]{Bezanson_2013}
{Bezanson}, R., {van Dokkum}, P.~G., {van de Sande}, J., {et~al.} 2013, \apjl, 779, L21

\bibitem[{{Binh} {et~al.}(2025){Binh}, {Long}, {Antwi-Danso}, {Andrews}, {Toni}, {Champagne}, {Akins}, {Anderson}, {Arango-Toro}, {Casey}, {Cheng}, {Cooper}, {Drakos}, {Faisst}, {Franco}, {Gammon}, {Hirschmann}, {Ilbert}, {Kartaltepe}, {Koekemoer}, {Liu}, {Magdis}, {Maturi}, {McCracken}, {Moscardini}, {Paquereau}, {Rhodes}, {Rich}, {Robertson}, {Shamyati}, {Shuntov}, \& {Xu}}]{Binh_2025}
{Binh}, N., {Long}, A.~S., {Antwi-Danso}, J., {et~al.} 2025, arXiv e-prints, arXiv:2512.14881

\bibitem[{{Brammer}(2023)}]{brammer_2023_msaexp}
{Brammer}, G. 2023, {msaexp: NIRSpec analyis tools}

\bibitem[{{Byrne} {et~al.}(2022){Byrne}, {Stanway}, {Eldridge}, {McSwiney}, \& {Townsend}}]{Byrne_2022}
{Byrne}, C.~M., {Stanway}, E.~R., {Eldridge}, J.~J., {McSwiney}, L., \& {Townsend}, O.~T. 2022, \mnras, 512, 5329

\bibitem[{{Cannarozzo} {et~al.}(2020){Cannarozzo}, {Sonnenfeld}, \& {Nipoti}}]{Cannarozzo_2020}
{Cannarozzo}, C., {Sonnenfeld}, A., \& {Nipoti}, C. 2020, \mnras, 498, 1101

\bibitem[{{Cappellari}(2017)}]{cappellari_2017}
{Cappellari}, M. 2017, \mnras, 466, 798

\bibitem[{{Cappellari}(2023)}]{cappellari_2023}
{Cappellari}, M. 2023, \mnras, 526, 3273

\bibitem[{{Cappellari} {et~al.}(2006){Cappellari}, {Bacon}, {Bureau}, {Damen}, {Davies}, {de Zeeuw}, {Emsellem}, {Falc{\'o}n-Barroso}, {Krajnovi{\'c}}, {Kuntschner}, {McDermid}, {Peletier}, {Sarzi}, {van den Bosch}, \& {van de Ven}}]{cappellari_2006}
{Cappellari}, M., {Bacon}, R., {Bureau}, M., {et~al.} 2006, \mnras, 366, 1126

\bibitem[{{Carnall} {et~al.}(2024){Carnall}, {Cullen}, {McLure}, {McLeod}, {Begley}, {Donnan}, {Dunlop}, {Shapley}, {Rowlands}, {Almaini}, {Arellano-C{\'o}rdova}, {Barrufet}, {Cimatti}, {Ellis}, {Grogin}, {Hamadouche}, {Illingworth}, {Koekemoer}, {Leung}, {Lovell}, {P{\'e}rez-Gonz{\'a}lez}, {Santini}, {Stanton}, \& {Wild}}]{carnall_2024}
{Carnall}, A.~C., {Cullen}, F., {McLure}, R.~J., {et~al.} 2024, arXiv e-prints, arXiv:2405.02242

\bibitem[{{Carnall} {et~al.}(2022){Carnall}, {McLeod}, {McLure}, {Dunlop}, {Begley}, {Cullen}, {Donnan}, {Hamadouche}, {Jewell}, {Jones}, {Pollock}, \& {Wild}}]{carnall_2022}
{Carnall}, A.~C., {McLeod}, D.~J., {McLure}, R.~J., {et~al.} 2022, arXiv e-prints, arXiv:2208.00986

\bibitem[{{Carnall} {et~al.}(2018){Carnall}, {McLure}, {Dunlop}, \& {Dav{\'e}}}]{carnall_2018}
{Carnall}, A.~C., {McLure}, R.~J., {Dunlop}, J.~S., \& {Dav{\'e}}, R. 2018, \mnras, 480, 4379

\bibitem[{{Carnall} {et~al.}(2023){Carnall}, {McLure}, {Dunlop}, {McLeod}, {Wild}, {Cullen}, {Magee}, {Begley}, {Cimatti}, {Donnan}, {Hamadouche}, {Jewell}, \& {Walker}}]{carnall_2023b}
{Carnall}, A.~C., {McLure}, R.~J., {Dunlop}, J.~S., {et~al.} 2023, \nat, 619, 716

\bibitem[{{Carollo} {et~al.}(2013){Carollo}, {Bschorr}, {Renzini}, {Lilly}, {Capak}, {Cibinel}, {Ilbert}, {Onodera}, {Scoville}, {Cameron}, {Mobasher}, {Sanders}, \& {Taniguchi}}]{Carollo_2013}
{Carollo}, C.~M., {Bschorr}, T.~J., {Renzini}, A., {et~al.} 2013, \apj, 773, 112

\bibitem[{{Cheng} {et~al.}(2026){Cheng}, {Slob}, {Kriek}, {Beverage}, {van Dokkum}, {Bezanson}, {Brammer}, {Conroy}, {de Graaff}, {Eftekhari}, {Feldmann}, {Goesaert}, {Gu}, {Leja}, {Lorenz}, {Mancera Pi{\~n}a}, {Mart{\'\i}n-Navarro}, {Newman}, {Price}, {Shapley}, {Sharda}, {Suess}, {van der Wel}, \& {Weisz}}]{Cheng_2026}
{Cheng}, C.~M., {Slob}, M., {Kriek}, M., {et~al.} 2026, Nature Astronomy [\eprint[arXiv]{2601.20864}]

\bibitem[{{Conroy} \& {Gunn}(2010)}]{conroy_2010}
{Conroy}, C. \& {Gunn}, J.~E. 2010, \apj, 712, 833

\bibitem[{{Conselice} {et~al.}(2022){Conselice}, {Mundy}, {Ferreira}, \& {Duncan}}]{Conselice_2022}
{Conselice}, C.~J., {Mundy}, C.~J., {Ferreira}, L., \& {Duncan}, K. 2022, \apj, 940, 168

\bibitem[{{Damjanov} {et~al.}(2022){Damjanov}, {Sohn}, {Utsumi}, {Geller}, \& {Dell'Antonio}}]{Damjanov_2022}
{Damjanov}, I., {Sohn}, J., {Utsumi}, Y., {Geller}, M.~J., \& {Dell'Antonio}, I. 2022, \apj, 929, 61

\bibitem[{{Davies} {et~al.}(2024){Davies}, {Belli}, {Park}, {Mendel}, {Johnson}, {Conroy}, {Benton}, {Bugiani}, {Emami}, {Leja}, {Li}, {Maheson}, {Mathews}, {Naidu}, {Nelson}, {Tacchella}, {Terrazas}, \& {Weinberger}}]{davies_2024}
{Davies}, R.~L., {Belli}, S., {Park}, M., {et~al.} 2024, \mnras, 528, 4976

\bibitem[{{de Graaff} {et~al.}(2021){de Graaff}, {Bezanson}, {Franx}, {van der Wel}, {Holden}, {van de Sande}, {Bell}, {D'Eugenio}, {Maseda}, {Muzzin}, {Sobral}, {Straatman}, \& {Wu}}]{deGraaff_2021}
{de Graaff}, A., {Bezanson}, R., {Franx}, M., {et~al.} 2021, \apj, 913, 103

\bibitem[{{de Graaff} {et~al.}(2025){de Graaff}, {Brammer}, {Weibel}, {Lewis}, {Maseda}, {Oesch}, {Bezanson}, {Boogaard}, {Cleri}, {Cooper}, {Gottumukkala}, {Greene}, {Hirschmann}, {Hviding}, {Katz}, {Labb{\'e}}, {Leja}, {Matthee}, {McConachie}, {Miller}, {Naidu}, {Price}, {Rix}, {Setton}, {Suess}, {Wang}, {Whitaker}, \& {Williams}}]{degraaff_2024_rubies}
{de Graaff}, A., {Brammer}, G., {Weibel}, A., {et~al.} 2025, \aap, 697, A189

\bibitem[{{de Graaff} {et~al.}(2024){de Graaff}, {Setton}, {Brammer}, {Cutler}, {Suess}, {Labbe}, {Leja}, {Weibel}, {Maseda}, {Whitaker}, {Bezanson}, {Boogaard}, {Cleri}, {De Lucia}, {Franx}, {Greene}, {Hirschmann}, {Matthee}, {McConachie}, {Naidu}, {Oesch}, {Price}, {Rix}, {Valentino}, {Wang}, \& {Williams}}]{deGraaff_2024}
{de Graaff}, A., {Setton}, D.~J., {Brammer}, G., {et~al.} 2024, arXiv e-prints, arXiv:2404.05683

\bibitem[{{D'Eugenio} {et~al.}(2024){D'Eugenio}, {P{\'e}rez-Gonz{\'a}lez}, {Maiolino}, {Scholtz}, {Perna}, {Circosta}, {{\"U}bler}, {Arribas}, {B{\"o}ker}, {Bunker}, {Carniani}, {Charlot}, {Chevallard}, {Cresci}, {Curtis-Lake}, {Jones}, {Kumari}, {Lamperti}, {Looser}, {Parlanti}, {Rix}, {Robertson}, {Rodr{\'\i}guez Del Pino}, {Tacchella}, {Venturi}, \& {Willott}}]{d'eugenio_2023}
{D'Eugenio}, F., {P{\'e}rez-Gonz{\'a}lez}, P.~G., {Maiolino}, R., {et~al.} 2024, Nature Astronomy, 8, 1443

\bibitem[{{Djorgovski} \& {Davis}(1987)}]{djorgovski_1987}
{Djorgovski}, S. \& {Davis}, M. 1987, \apj, 313, 59

\bibitem[{{Dolag} {et~al.}(2025){Dolag}, {Remus}, {Valenzuela}, {Kimmig}, {Seidel}, {Fortune}, {Stoiber}, {Ivleva}, {Hoffmann}, {Biffi}, {Marini}, {Popesso}, \& {Vladutescu-Zopp}}]{Dolag_2025}
{Dolag}, K., {Remus}, R.-S., {Valenzuela}, L.~M., {et~al.} 2025, arXiv e-prints, arXiv:2504.01061

\bibitem[{{Edward} {et~al.}(2026){Edward}, {Antwi-Danso}, {Muzzin}, {Forrest}, {McConachie}, {Beverage}, {Chang}, {Cooper}, {Gomez}, {Hamadouche}, {Henry}, {Lei}, {Marchesini}, {Noble}, {Urbano Stawinski}, {Wilson}, \& {Wisz}}]{Edward_2026}
{Edward}, A.~H., {Antwi-Danso}, J., {Muzzin}, A., {et~al.} 2026, arXiv e-prints, arXiv:2605.27555

\bibitem[{{Esdaile} {et~al.}(2021){Esdaile}, {Glazebrook}, {Labb{\'e}}, {Taylor}, {Schreiber}, {Nanayakkara}, {Kacprzak}, {Oesch}, {Tran}, {Papovich}, {Spitler}, \& {Straatman}}]{esdaile_2021}
{Esdaile}, J., {Glazebrook}, K., {Labb{\'e}}, I., {et~al.} 2021, \apjl, 908, L35

\bibitem[{{Faber} \& {Jackson}(1976)}]{faber_1976}
{Faber}, S.~M. \& {Jackson}, R.~E. 1976, \apj, 204, 668

\bibitem[{{Fagioli} {et~al.}(2016){Fagioli}, {Carollo}, {Renzini}, {Lilly}, {Onodera}, \& {Tacchella}}]{Fagioli_2016}
{Fagioli}, M., {Carollo}, C.~M., {Renzini}, A., {et~al.} 2016, \apj, 831, 173

\bibitem[{{Falc{\'o}n-Barroso} {et~al.}(2011){Falc{\'o}n-Barroso}, {S{\'a}nchez-Bl{\'a}zquez}, {Vazdekis}, {Ricciardelli}, {Cardiel}, {Cenarro}, {Gorgas}, \& {Peletier}}]{falcon-barroso_2011}
{Falc{\'o}n-Barroso}, J., {S{\'a}nchez-Bl{\'a}zquez}, P., {Vazdekis}, A., {et~al.} 2011, \aap, 532, A95

\bibitem[{{Forrest} {et~al.}(2026){Forrest}, {Muzzin}, {Marchesini}, {Pan}, {Ozden}, {Antwi-Danso}, {Chang}, {Cooper}, {Edward}, {Gomez}, {Kimmig}, {Lemaux}, {McConachie}, {Noble}, {Remus}, {Urbano Stawinski}, {Wilson}, \& {Wisz}}]{Forrest_2026}
{Forrest}, B., {Muzzin}, A., {Marchesini}, D., {et~al.} 2026, Nature Astronomy [\eprint[arXiv]{2508.10987}]

\bibitem[{{Forrest} {et~al.}(2022){Forrest}, {Wilson}, {Muzzin}, {Marchesini}, {Cooper}, {Marsan}, {Annunziatella}, {McConachie}, {Zaidi}, {Gomez}, {Urbano Stawinski}, {Chang}, {de Lucia}, {La Barbera}, {Lubin}, {Nantais}, {Pe{\~n}a}, {Saracco}, {Surace}, \& {Stefanon}}]{forrest_2022}
{Forrest}, B., {Wilson}, G., {Muzzin}, A., {et~al.} 2022, \apj, 938, 109

\bibitem[{{Genin} {et~al.}(2025){Genin}, {Shuntov}, {Brammer}, {Allen}, {Ito}, {Magdis}, {Matharu}, {Oesch}, {Toft}, \& {Valentino}}]{Genin2025}
{Genin}, A., {Shuntov}, M., {Brammer}, G., {et~al.} 2025, \aap, 699, A343

\bibitem[{{Goyal} {et~al.}(2025){Goyal}, {Park}, {Lee}, {Hong}, {Gibson}, {Pichon}, \& {Kim}}]{Goyal_2025}
{Goyal}, P., {Park}, C., {Lee}, J., {et~al.} 2025, \aap, 704, A315

\bibitem[{{Hamadouche} {et~al.}(2022){Hamadouche}, {Carnall}, {McLure}, {Dunlop}, {McLeod}, {Cullen}, {Begley}, {Bolzonella}, {Buitrago}, {Castellano}, {Cucciati}, {Fontana}, {Gargiulo}, {Moresco}, {Pozzetti}, \& {Zamorani}}]{Hamadouche_2022}
{Hamadouche}, M.~L., {Carnall}, A.~C., {McLure}, R.~J., {et~al.} 2022, \mnras, 512, 1262

\bibitem[{{Haryana} {et~al.}(2025){Haryana}, {Akiyama}, {Abdurro'uf}, {Wulandari}, {Alfonzo}, {Lee}, {Matsumoto}, {Sutanto}, {Effendi}, {Fitriana}, {Huda}, {Jaelani}, {Kusuma}, {Puspitarini}, \& {Triani}}]{Haryana_2025}
{Haryana}, N.~S., {Akiyama}, M., {Abdurro'uf}, {et~al.} 2025, \apj, 994, 215

\bibitem[{{Heintz} {et~al.}(2025){Heintz}, {Brammer}, {Watson}, {Oesch}, {Keating}, {Hayes}, {Abdurro'uf}, {Arellano-C{\'o}rdova}, {Carnall}, {Christiansen}, {Cullen}, {Dav{\'e}}, {Dayal}, {Ferrara}, {Finlator}, {Fynbo}, {Flury}, {Gelli}, {Gillman}, {Gottumukkala}, {Gould}, {Greve}, {Hardin}, {Hsiao}, {Hutter}, {Jakobsson}, {Killi}, {Khosravaninezhad}, {Laursen}, {Lee}, {Magdis}, {Matthee}, {Naidu}, {Narayanan}, {Pollock}, {Prescott}, {Rusakov}, {Shuntov}, {Sneppen}, {Smit}, {Tanvir}, {Terp}, {Toft}, {Valentino}, {Vijayan}, {Weaver}, {Wise}, \& {Witstok}}]{heintz_2025}
{Heintz}, K.~E., {Brammer}, G.~B., {Watson}, D., {et~al.} 2025, \aap, 693, A60

\bibitem[{{Hill} {et~al.}(2016){Hill}, {Muzzin}, {Franx}, \& {van de Sande}}]{Hill_2016}
{Hill}, A.~R., {Muzzin}, A., {Franx}, M., \& {van de Sande}, J. 2016, \apj, 819, 74

\bibitem[{{Hyde} \& {Bernardi}(2009)}]{Hyde_2009}
{Hyde}, J.~B. \& {Bernardi}, M. 2009, \mnras, 396, 1171

\bibitem[{{Ito} {et~al.}(2026{\natexlab{a}}){Ito}, {Valentino}, {Baker}, {Brammer}, {Gottumukkala}, {Kakimoto}, {Lagos}, {Onodera}, {Pensabene}, {Scarpe}, {Tanaka}, {Whitaker}, {Reddy}, {Sanders}, \& {Shapley}}]{Ito_2026}
{Ito}, K., {Valentino}, F., {Baker}, W.~M., {et~al.} 2026{\natexlab{a}}, \aap, 710, A122

\bibitem[{{Ito} {et~al.}(2024){Ito}, {Valentino}, {Brammer}, {Faisst}, {Gillman}, {G{\'o}mez-Guijarro}, {Gould}, {Heintz}, {Ilbert}, {Jespersen}, {Kokorev}, {Kubo}, {Magdis}, {McPartland}, {Onodera}, {Rizzo}, {Tanaka}, {Toft}, {Vijayan}, {Weaver}, {Whitaker}, \& {Wright}}]{ito_2024}
{Ito}, K., {Valentino}, F., {Brammer}, G., {et~al.} 2024, \apj, 964, 192

\bibitem[{{Ito} {et~al.}(2026{\natexlab{b}}){Ito}, {Valentino}, {Brammer}, {Hamadouche}, {Whitaker}, {Kokorev}, {Zhu}, {Kakimoto}, {Wu}, {Antwi-Danso}, {Baker}, {Ceverino}, {Faisst}, {Farcy}, {Fujimoto}, {Gallazzi}, {Gillman}, {Gottumukkala}, {Heintz}, {Hirschmann}, {Jespersen}, {Kubo}, {Lee}, {Magdis}, {Onodera}, {Shimakawa}, {Tanaka}, {Toft}, \& {Weaver}}]{Ito_2026a}
{Ito}, K., {Valentino}, F., {Brammer}, G., {et~al.} 2026{\natexlab{b}}, \aap, 710, A364

\bibitem[{{Ito} {et~al.}(2025){Ito}, {Valentino}, {Farcy}, {De Lucia}, {Lagos}, {Hirschmann}, {Brammer}, {de Graaff}, {Bl{\'a}nquez-Ses{\'e}}, {Ceverino}, {Faisst}, {Fontanot}, {Gillman}, {Hamadouche}, {Heintz}, {Jin}, {Jespersen}, {Kubo}, {Lee}, {Magdis}, {Man}, {Onodera}, {Rizzo}, {Shimakawa}, {Tanaka}, {Toft}, {Whitaker}, {Xie}, \& {Zhu}}]{ito_2025b}
{Ito}, K., {Valentino}, F., {Farcy}, M., {et~al.} 2025, arXiv e-prints, arXiv:2503.01953

\bibitem[{{Ji} {et~al.}(2026){Ji}, {Williams}, {Suess}, {Tacchella}, {Johnson}, {Robertson}, {Alberts}, {Baker}, {Baum}, {Bhatawdekar}, {Bonaventura}, {Boyett}, {Bunker}, {Carniani}, {Charlot}, {Chen}, {Chevallard}, {Curtis-Lake}, {D'Eugenio}, {de Graaff}, {DeCoursey}, {Egami}, {Eisenstein}, {Hainline}, {Hausen}, {Helton}, {Looser}, {Lyu}, {Maiolino}, {Maseda}, {Nelson}, {Rieke}, {Rieke}, {Rix}, {Sandles}, {Sun}, {{\"U}bler}, {Willmer}, {Willott}, \& {Witstok}}]{Ji_2026}
{Ji}, Z., {Williams}, C.~C., {Suess}, K.~A., {et~al.} 2026, \apj, 998, 239

\bibitem[{{Kawinwanichakij} {et~al.}(2025){Kawinwanichakij}, {Glazebrook}, {Nanayakkara}, {Kacprzak}, {Chittenden}, {Jacobs}, {Chandro-G{\'o}mez}, {Lagos}, {Marchesini}, {Mart{\'\i}nez-Mar{\'\i}n}, {Oesch}, \& {Remus}}]{Kawinwanichakij_2025}
{Kawinwanichakij}, L., {Glazebrook}, K., {Nanayakkara}, T., {et~al.} 2025, arXiv e-prints, arXiv:2505.03089

\bibitem[{{Kriek} {et~al.}(2024){Kriek}, {Beverage}, {Price}, {Suess}, {Barro}, {Bezanson}, {Conroy}, {Cutler}, {Franx}, {Lin}, {Lorenz}, {Ma}, {Momcheva}, {Mowla}, {Pasha}, {van Dokkum}, \& {Whitaker}}]{kriek_2024}
{Kriek}, M., {Beverage}, A.~G., {Price}, S.~H., {et~al.} 2024, \apj, 966, 36

\bibitem[{{Kroupa}(2001)}]{kroupa_2001}
{Kroupa}, P. 2001, \mnras, 322, 231

\bibitem[{{Kubo} {et~al.}(2018){Kubo}, {Tanaka}, {Yabe}, {Toft}, {Stockmann}, \& {G{\'o}mez-Guijarro}}]{kubo_2018}
{Kubo}, M., {Tanaka}, M., {Yabe}, K., {et~al.} 2018, \apj, 867, 1

\bibitem[{{Leja} {et~al.}(2019){Leja}, {Johnson}, {Conroy}, {van Dokkum}, {Speagle}, {Brammer}, {Momcheva}, {Skelton}, {Whitaker}, {Franx}, \& {Nelson}}]{Leja_2019b}
{Leja}, J., {Johnson}, B.~D., {Conroy}, C., {et~al.} 2019, \apj, 877, 140

\bibitem[{{Madau} \& {Dickinson}(2014)}]{Madau_2014}
{Madau}, P. \& {Dickinson}, M. 2014, \araa, 52, 415

\bibitem[{{Martorano} {et~al.}(2024){Martorano}, {van der Wel}, {Baes}, {Bell}, {Brammer}, {Franx}, \& {Nersesian}}]{Martorano_2024}
{Martorano}, M., {van der Wel}, A., {Baes}, M., {et~al.} 2024, \apj, 972, 134

\bibitem[{{McLeod} {et~al.}(2021){McLeod}, {McLure}, {Dunlop}, {Cullen}, {Carnall}, \& {Duncan}}]{McLeod_2021}
{McLeod}, D.~J., {McLure}, R.~J., {Dunlop}, J.~S., {et~al.} 2021, \mnras, 503, 4413

\bibitem[{{Mendel} {et~al.}(2020){Mendel}, {Beifiori}, {Saglia}, {Bender}, {Brammer}, {Chan}, {F{\"o}rster Schreiber}, {Fossati}, {Galametz}, {Momcheva}, {Nelson}, {Wilman}, \& {Wuyts}}]{mendel_2020}
{Mendel}, J.~T., {Beifiori}, A., {Saglia}, R.~P., {et~al.} 2020, \apj, 899, 87

\bibitem[{{Mowla} {et~al.}(2019){Mowla}, {van Dokkum}, {Brammer}, {Momcheva}, {van der Wel}, {Whitaker}, {Nelson}, {Bezanson}, {Muzzin}, {Franx}, {MacKenty}, {Leja}, {Kriek}, \& {Marchesini}}]{Mowla_2019}
{Mowla}, L.~A., {van Dokkum}, P., {Brammer}, G.~B., {et~al.} 2019, \apj, 880, 57

\bibitem[{{Newman} {et~al.}(2012){Newman}, {Ellis}, {Bundy}, \& {Treu}}]{Newman_2012}
{Newman}, A.~B., {Ellis}, R.~S., {Bundy}, K., \& {Treu}, T. 2012, \apj, 746, 162

\bibitem[{{Newman} {et~al.}(2026){Newman}, {Gu}, {Belli}, {Ellis}, {Gangula}, {Greene}, {Walsh}, {Suyu}, {Ertl}, {Caminha}, {Granata}, {Grillo}, {Schuldt}, {Barone}, {Bird}, {Glazebrook}, {Jafariyazani}, {Kriek}, {Matthews}, {Morishita}, {Nanayakkara}, {Pierel}, {Acebr{\'o}n}, {Bergamini}, {Cha}, {Diego}, {Foo}, {Frye}, {Fudamoto}, {Jee}, {Kamieneski}, {Koekemoer}, {Meena}, {Nishida}, {Oguri}, {Rosati}, \& {Zitrin}}]{Newman_2026}
{Newman}, A.~B., {Gu}, M., {Belli}, S., {et~al.} 2026, Science, 392, 1065

\bibitem[{{Nipoti}(2025)}]{Nipoti_2025}
{Nipoti}, C. 2025, \aap, 697, A74

\bibitem[{{Oke} \& {Gunn}(1983)}]{oke_1983}
{Oke}, J.~B. \& {Gunn}, J.~E. 1983, \apj, 266, 713

\bibitem[{{Oser} {et~al.}(2012){Oser}, {Naab}, {Ostriker}, \& {Johansson}}]{Oser_2012}
{Oser}, L., {Naab}, T., {Ostriker}, J.~P., \& {Johansson}, P.~H. 2012, \apj, 744, 63

\bibitem[{{Pacifici} {et~al.}(2023){Pacifici}, {Iyer}, {Mobasher}, {da Cunha}, {Acquaviva}, {Burgarella}, {Calistro Rivera}, {Carnall}, {Chang}, {Chartab}, {Cooke}, {Fairhurst}, {Kartaltepe}, {Leja}, {Ma{\l}ek}, {Salmon}, {Torelli}, {Vidal-Garc{\'\i}a}, {Boquien}, {Brammer}, {Brown}, {Capak}, {Chevallard}, {Circosta}, {Croton}, {Davidzon}, {Dickinson}, {Duncan}, {Faber}, {Ferguson}, {Fontana}, {Guo}, {Haeussler}, {Hemmati}, {Jafariyazani}, {Kassin}, {Larson}, {Lee}, {Mantha}, {Marchi}, {Nayyeri}, {Newman}, {Pandya}, {Pforr}, {Reddy}, {Sanders}, {Shah}, {Shahidi}, {Stevans}, {Triani}, {Tyler}, {Vanderhoof}, {de la Vega}, {Wang}, \& {Weston}}]{Pacifici_2023}
{Pacifici}, C., {Iyer}, K.~G., {Mobasher}, B., {et~al.} 2023, \apj, 944, 141

\bibitem[{{Park} {et~al.}(2024){Park}, {Belli}, {Conroy}, {Johnson}, {Davies}, {Leja}, {Tacchella}, {Mendel}, {Benton}, {Bugiani}, {Emami}, {Khoram}, {Li}, {Maheson}, {Mathews}, {Naidu}, {Nelson}, {Terrazas}, \& {Weinberger}}]{park_2024}
{Park}, M., {Belli}, S., {Conroy}, C., {et~al.} 2024, \apj, 976, 72

\bibitem[{{Pascalau} {et~al.}(2026){Pascalau}, {D'Eugenio}, {Tacchella}, {Maiolino}, {Cappellari}, {Duan}, {Lagos}, {Bunker}, {Jones}, {Scholtz}, {{\"U}bler}, {Cresci}, {Arribas}, {Perna}, {van der Wel}, {Danhaive}, {McClymont}, {Williams}, {de Graaff}, {Vani}, {Maseda}, {Carnall}, {Charlot}, {Carniani}, {Goh}, {Ji}, \& {P{\'e}rez Gonz{\'a}lez}}]{Pascalau_2026}
{Pascalau}, R.~G., {D'Eugenio}, F., {Tacchella}, S., {et~al.} 2026, \mnras, 547, stag210

\bibitem[{{Pasha} \& {Miller}(2023)}]{pysersic}
{Pasha}, I. \& {Miller}, T.~B. 2023, The Journal of Open Source Software, 8, 5703

\bibitem[{{Poggianti} {et~al.}(2013){Poggianti}, {Moretti}, {Calvi}, {D'Onofrio}, {Valentinuzzi}, {Fritz}, \& {Renzini}}]{Poggianti_2013}
{Poggianti}, B.~M., {Moretti}, A., {Calvi}, R., {et~al.} 2013, \apj, 777, 125

\bibitem[{{Pollock} {et~al.}(2025){Pollock}, {Gottumukkala}, {Heintz}, {Brammer}, {Roberts-Borsani}, {Oesch}, {Witstok}, {Arellano-C{\'o}rdova}, {Cullen}, {Scholte}, {Terp}, {Rowland}, {Sneppen}, {Ito}, {Valentino}, {Matthee}, {Watson}, \& {Toft}}]{pollock_2025}
{Pollock}, C.~L., {Gottumukkala}, R., {Heintz}, K.~E., {et~al.} 2025, arXiv e-prints, arXiv:2506.15779

\bibitem[{{S{\'a}nchez-Bl{\'a}zquez} {et~al.}(2006){S{\'a}nchez-Bl{\'a}zquez}, {Peletier}, {Jim{\'e}nez-Vicente}, {Cardiel}, {Cenarro}, {Falc{\'o}n-Barroso}, {Gorgas}, {Selam}, \& {Vazdekis}}]{Sanchez-Blazquez_2006}
{S{\'a}nchez-Bl{\'a}zquez}, P., {Peletier}, R.~F., {Jim{\'e}nez-Vicente}, J., {et~al.} 2006, \mnras, 371, 703

\bibitem[{{Scarpe} {et~al.}(2026){Scarpe}, {Valentino}, {Ito}, {Baker}, {Pensabene}, \& {Zhu}}]{Scarpe_2026}
{Scarpe}, G., {Valentino}, F., {Ito}, K., {et~al.} 2026, \aap, 711, A177

\bibitem[{{Schreiber} {et~al.}(2018){Schreiber}, {Labb{\'e}}, {Glazebrook}, {Bekiaris}, {Papovich}, {Costa}, {Elbaz}, {Kacprzak}, {Nanayakkara}, {Oesch}, {Pannella}, {Spitler}, {Straatman}, {Tran}, \& {Wang}}]{schreiber_2018b}
{Schreiber}, C., {Labb{\'e}}, I., {Glazebrook}, K., {et~al.} 2018, \aap, 611, A22

\bibitem[{{Schreiber} {et~al.}(2015){Schreiber}, {Pannella}, {Elbaz}, {B{\'e}thermin}, {Inami}, {Dickinson}, {Magnelli}, {Wang}, {Aussel}, {Daddi}, {Juneau}, {Shu}, {Sargent}, {Buat}, {Faber}, {Ferguson}, {Giavalisco}, {Koekemoer}, {Magdis}, {Morrison}, {Papovich}, {Santini}, \& {Scott}}]{schreiber_2015}
{Schreiber}, C., {Pannella}, M., {Elbaz}, D., {et~al.} 2015, \aap, 575, A74

\bibitem[{{S\'ersic}(1968)}]{sersic_1968}
{S\'ersic}, J.~L. 1968, {Atlas de Galaxias Australes}

\bibitem[{{Shuntov} {et~al.}(2026){Shuntov}, {Ilbert}, {Lagos}, {Toft}, {Valentino}, {Mercier}, {Akins}, {Binh}, {Brinch}, {Casey}, {Franco}, {Gentile}, {Gozaliasl}, {Haghjoo}, {Harish}, {Hirschmann}, {Huertas-Company}, {Jin}, {Kartaltepe}, {Koekemoer}, {Laigle}, {Lewis}, {Magdis}, {Joy McCracken}, {Mobasher}, {Moutard}, {Oesch}, {Paquereau}, {Renzini}, {Rich}, {Sanders}, {Toni}, {Tresse}, {Weibel}, {Weaver}, \& {Yang}}]{Shuntov_2026}
{Shuntov}, M., {Ilbert}, O., {Lagos}, C. d.~P., {et~al.} 2026, \aap, 707, A391

\bibitem[{{Slob} {et~al.}(2024){Slob}, {Kriek}, {Beverage}, {Suess}, {Barro}, {Bezanson}, {Brammer}, {Cheng}, {Conroy}, {de Graaff}, {F{\"o}rster Schreiber}, {Franx}, {Lorenz}, {Mancera Pi{\~n}a}, {Marchesini}, {Muzzin}, {Newman}, {Price}, {Shapley}, {Stefanon}, {van Dokkum}, \& {Weisz}}]{Slob_2024}
{Slob}, M., {Kriek}, M., {Beverage}, A.~G., {et~al.} 2024, \apj, 973, 131

\bibitem[{{Slob} {et~al.}(2025){Slob}, {Kriek}, {de Graaff}, {Cheng}, {Beverage}, {Bezanson}, {Forster Schreiber}, {Lorenz}, {Mancera Pi{\~n}a}, {Marchesini}, {Muzzin}, {Newman}, {Price}, {Suess}, {van de Sande}, {van Dokkum}, \& {Weisz}}]{Slob_2025}
{Slob}, M., {Kriek}, M., {de Graaff}, A., {et~al.} 2025, arXiv e-prints, arXiv:2506.04310

\bibitem[{{Stockmann} {et~al.}(2021){Stockmann}, {J{\o}rgensen}, {Toft}, {Conselice}, {Faisst}, {Margalef-Bentabol}, {Gallazzi}, {Zibetti}, {Brammer}, {G{\'o}mez-Guijarro}, {Hirschmann}, {Lagos}, {Valentino}, \& {Zabl}}]{stockmann_2021}
{Stockmann}, M., {J{\o}rgensen}, I., {Toft}, S., {et~al.} 2021, \apj, 908, 135

\bibitem[{{Suess} {et~al.}(2023){Suess}, {Williams}, {Robertson}, {Ji}, {Johnson}, {Nelson}, {Alberts}, {Hainline}, {D'Eugenio}, {{\"U}bler}, {Rieke}, {Rieke}, {Bunker}, {Carniani}, {Charlot}, {Eisenstein}, {Maiolino}, {Stark}, {Tacchella}, \& {Willott}}]{Suess_2023}
{Suess}, K.~A., {Williams}, C.~C., {Robertson}, B., {et~al.} 2023, \apjl, 956, L42

\bibitem[{{Tanaka} {et~al.}(2019){Tanaka}, {Valentino}, {Toft}, {Onodera}, {Shimakawa}, {Ceverino}, {Faisst}, {Gallazzi}, {G{\'o}mez-Guijarro}, {Kubo}, {Magdis}, {Steinhardt}, {Stockmann}, {Yabe}, \& {Zabl}}]{tanaka_2019}
{Tanaka}, M., {Valentino}, F., {Toft}, S., {et~al.} 2019, \apjl, 885, L34

\bibitem[{{Taylor} {et~al.}(2026){Taylor}, {Carnall}, {Maltby}, {Almaini}, {Leung}, {Stevenson}, {Negri}, {Cullen}, {Wild}, {McLure}, {Shapley}, {Arellano-C{\'o}rdova}, {Begley}, {Bondestam}, {de Lisle}, {Donnan}, {Dunlop}, {Ellis}, {Hewitt}, {Koekemoer}, {Liu}, {McLeod}, {Rowlands}, {Sanders}, {Scholte}, {Skarbinski}, \& {Stanton}}]{Taylor_2026}
{Taylor}, E., {Carnall}, A.~C., {Maltby}, D., {et~al.} 2026, \mnras, 549, stag918

\bibitem[{{Toft} {et~al.}(2017){Toft}, {Zabl}, {Richard}, {Gallazzi}, {Zibetti}, {Prescott}, {Grillo}, {Man}, {Lee}, {G{\'o}mez-Guijarro}, {Stockmann}, {Magdis}, \& {Steinhardt}}]{Toft_2017}
{Toft}, S., {Zabl}, J., {Richard}, J., {et~al.} 2017, \nat, 546, 510

\bibitem[{{Treu} {et~al.}(1999){Treu}, {Stiavelli}, {Casertano}, {M{\o}ller}, \& {Bertin}}]{Treu_1999}
{Treu}, T., {Stiavelli}, M., {Casertano}, S., {M{\o}ller}, P., \& {Bertin}, G. 1999, \mnras, 308, 1037

\bibitem[{{Valentino} {et~al.}(2023){Valentino}, {Brammer}, {Gould}, {Kokorev}, {Fujimoto}, {Jespersen}, {Vijayan}, {Weaver}, {Ito}, {Tanaka}, {Ilbert}, {Magdis}, {Whitaker}, {Faisst}, {Gallazzi}, {Gillman}, {Gim{\'e}nez-Arteaga}, {G{\'o}mez-Guijarro}, {Kubo}, {Heintz}, {Hirschmann}, {Oesch}, {Onodera}, {Rizzo}, {Lee}, {Strait}, \& {Toft}}]{valentino_2023}
{Valentino}, F., {Brammer}, G., {Gould}, K. M.~L., {et~al.} 2023, \apj, 947, 20

\bibitem[{{Valentino} {et~al.}(2025){Valentino}, {Heintz}, {Brammer}, {Ito}, {Kokorev}, {Whitaker}, {Gallazzi}, {de Graaff}, {Weibel}, {Frye}, {Kamieneski}, {Jin}, {Ceverino}, {Faisst}, {Farcy}, {Fujimoto}, {Gillman}, {Gottumukkala}, {Hamadouche}, {Harrington}, {Hirschmann}, {Jespersen}, {Kakimoto}, {Kubo}, {Lagos}, {Lee}, {Magdis}, {Man}, {Onodera}, {Rizzo}, {Shimakawa}, {Setton}, {Tanaka}, {Toft}, {Wu}, \& {Zhu}}]{valentino_2025}
{Valentino}, F., {Heintz}, K.~E., {Brammer}, G., {et~al.} 2025, arXiv e-prints, arXiv:2503.01990

\bibitem[{{Valentino} {et~al.}(2026){Valentino}, {Ito}, {Farcy}, {Fontanot}, {Lagos}, {De Lucia}, {Hirschmann}, {Brammer}, {Kokorev}, {Hamadouche}, {Zhu}, {Scarpe}, {Pensabene}, {Whitaker}, {Baker}, {Araya-Araya}, {Antwi-Danso}, {Ceverino}, {Faisst}, {Fujimoto}, {Gillman}, {Ilbert}, {Jespersen}, {Kakimoto}, {Kubo}, {Man}, {Magdis}, {Onodera}, {Shimakawa}, {Tanaka}, {Toft}, {Xie}, {Weaver}, \& {Wu}}]{Valentino_2026}
{Valentino}, F., {Ito}, K., {Farcy}, M., {et~al.} 2026, arXiv e-prints, arXiv:2605.30424

\bibitem[{{van de Sande} {et~al.}(2013){van de Sande}, {Kriek}, {Franx}, {van Dokkum}, {Bezanson}, {Bouwens}, {Quadri}, {Rix}, \& {Skelton}}]{vandesande_2013}
{van de Sande}, J., {Kriek}, M., {Franx}, M., {et~al.} 2013, \apj, 771, 85

\bibitem[{{van der Wel} {et~al.}(2021){van der Wel}, {Bezanson}, {D'Eugenio}, {Straatman}, {Franx}, {van Houdt}, {Maseda}, {Gallazzi}, {Wu}, {Pacifici}, {Barisic}, {Brammer}, {Munoz-Mateos}, {Vervalcke}, {Zibetti}, {Sobral}, {de Graaff}, {Calhau}, {Kaushal}, {Muzzin}, {Bell}, \& {van Dokkum}}]{vanderWel_2021}
{van der Wel}, A., {Bezanson}, R., {D'Eugenio}, F., {et~al.} 2021, \apjs, 256, 44

\bibitem[{{van der Wel} {et~al.}(2014){van der Wel}, {Franx}, {van Dokkum}, {Skelton}, {Momcheva}, {Whitaker}, {Brammer}, {Bell}, {Rix}, {Wuyts}, {Ferguson}, {Holden}, {Barro}, {Koekemoer}, {Chang}, {McGrath}, {H{\"a}ussler}, {Dekel}, {Behroozi}, {Fumagalli}, {Leja}, {Lundgren}, {Maseda}, {Nelson}, {Wake}, {Patel}, {Labb{\'e}}, {Faber}, {Grogin}, \& {Kocevski}}]{vanderwel_2014}
{van der Wel}, A., {Franx}, M., {van Dokkum}, P.~G., {et~al.} 2014, \apj, 788, 28

\bibitem[{{van der Wel} {et~al.}(2022){van der Wel}, {van Houdt}, {Bezanson}, {Franx}, {D'Eugenio}, {Straatman}, {Bell}, {Muzzin}, {Sobral}, {Maseda}, {de Graaff}, \& {Holden}}]{vanderwel_2022}
{van der Wel}, A., {van Houdt}, J., {Bezanson}, R., {et~al.} 2022, \apj, 936, 9

\bibitem[{{van Dokkum} {et~al.}(2009){van Dokkum}, {Kriek}, \& {Franx}}]{vandokkum_2009}
{van Dokkum}, P.~G., {Kriek}, M., \& {Franx}, M. 2009, \nat, 460, 717

\bibitem[{{Weaver} {et~al.}(2022){Weaver}, {Davidzon}, {Toft}, {Ilbert}, {McCracken}, {Gould}, {Jespersen}, {Steinhardt}, {Lagos}, {Capak}, {Casey}, {Chartab}, {Faisst}, {Hayward}, {Kartaltepe}, {Kauffmann}, {Koekemoer}, {Kokorev}, {Laigle}, {Liu}, {Long}, {Magdis}, {McPartland}, {Milvang-Jensen}, {Mobasher}, {Moneti}, {Peng}, {Sanders}, {Shuntov}, {Sneppen}, {Valentino}, {Zalesky}, \& {Zamorani}}]{weaver_2022_smf}
{Weaver}, J.~R., {Davidzon}, I., {Toft}, S., {et~al.} 2022, arXiv e-prints, arXiv:2212.02512

\bibitem[{{Weibel} {et~al.}(2025){Weibel}, {de Graaff}, {Setton}, {Miller}, {Oesch}, {Brammer}, {Lagos}, {Whitaker}, {Williams}, {Baggen}, {Bezanson}, {Boogaard}, {Cleri}, {Greene}, {Hirschmann}, {Hviding}, {Kuruvanthodi}, {Labb{\'e}}, {Leja}, {Maseda}, {Matthee}, {McConachie}, {Naidu}, {Roberts-Borsani}, {Schaerer}, {Suess}, {Valentino}, {van Dokkum}, \& {Wang}}]{weibel_2025}
{Weibel}, A., {de Graaff}, A., {Setton}, D.~J., {et~al.} 2025, \apj, 983, 11

\bibitem[{{Wright} {et~al.}(2024){Wright}, {Whitaker}, {Weaver}, {Cutler}, {Wang}, {Carnall}, {Suess}, {Bezanson}, {Nelson}, {Miller}, {Ito}, \& {Valentino}}]{wright_2024}
{Wright}, L., {Whitaker}, K.~E., {Weaver}, J.~R., {et~al.} 2024, \apjl, 964, L10

\bibitem[{{Wu} {et~al.}(2018){Wu}, {van der Wel}, {Bezanson}, {Gallazzi}, {Pacifici}, {Straatman}, {Bari{\v{s}}i{\'c}}, {Bell}, {Chauke}, {van Houdt}, {Franx}, {Muzzin}, {Sobral}, \& {Wild}}]{Wu_2018}
{Wu}, P.-F., {van der Wel}, A., {Bezanson}, R., {et~al.} 2018, \apj, 868, 37

\bibitem[{{Yang} {et~al.}(2025){Yang}, {Kartaltepe}, {Franco}, {Ding}, {Achenbach}, {Arango-Toro}, {Casey}, {Drakos}, {Faisst}, {Gillman}, {Gozaliasl}, {Huertas-Company}, {Jin}, {Liu}, {Magdis}, {Massey}, {Silverman}, {Tanaka}, {Yu}, {Akins}, {Allen}, {Ilbert}, {Koekemoer}, {McCracken}, {Paquereau}, {Rhodes}, {Robertson}, {Shuntov}, \& {Toft}}]{Yang_2025}
{Yang}, L., {Kartaltepe}, J.~S., {Franco}, M., {et~al.} 2025, arXiv e-prints, arXiv:2504.07185

\bibitem[{{Zahid} {et~al.}(2016{\natexlab{a}}){Zahid}, {Damjanov}, {Geller}, {Hwang}, \& {Fabricant}}]{Zahid_2016_MFP}
{Zahid}, H.~J., {Damjanov}, I., {Geller}, M.~J., {Hwang}, H.~S., \& {Fabricant}, D.~G. 2016{\natexlab{a}}, \apj, 821, 101

\bibitem[{{Zahid} {et~al.}(2016{\natexlab{b}}){Zahid}, {Geller}, {Fabricant}, \& {Hwang}}]{Zahid_2016}
{Zahid}, H.~J., {Geller}, M.~J., {Fabricant}, D.~G., \& {Hwang}, H.~S. 2016{\natexlab{b}}, \apj, 832, 203

\bibitem[{{Zhang} {et~al.}(2026){Zhang}, {de Graaff}, {Setton}, {Price}, {Bezanson}, {del P. Lagos}, {Cutler}, {McConachie}, {Cleri}, {Cooper}, {Gottumukkala}, {Greene}, {Hirschmann}, {Khullar}, {Labbe}, {Leja}, {Maseda}, {Matthee}, {Miller}, {Nanayakkara}, {Suess}, {Wang}, {Whitaker}, \& {Williams}}]{Zhang_2026}
{Zhang}, Y., {de Graaff}, A., {Setton}, D.~J., {et~al.} 2026, \apj, 997, 252

\bibitem[{{Zhu} {et~al.}(2026){Zhu}, {Ito}, {Valentino}, {Hamadouche}, {Scarpe}, {Whitaker}, {Kakimoto}, {Baker}, {Gallazzi}, {Gillman}, {Gottumukkala}, {Jespersen}, {Lee}, {Man}, {Magdis}, {Onodera}, {Shimakawa}, {Vijayan}, \& {Wu}}]{Zhu_2026}
{Zhu}, P., {Ito}, K., {Valentino}, F., {et~al.} 2026, \aap, 712, A169

\end{thebibliography}
\begin{appendix}

\section{Effect of additive polynomials and choice of stellar templates in \textsc{pPXF} fitting}
\label{app:ppxftest}
As described in Section \ref{subsec:ppxf}, our measurement of stellar velocity dispersion is based on several assumptions during the fitting. Especially, the assumption of the order of the additive polynomial function and the choice of the stellar templates can have a significant impact on the results. 

\begin{figure*}[h]
    \centering
    \includegraphics[width=0.9\linewidth]{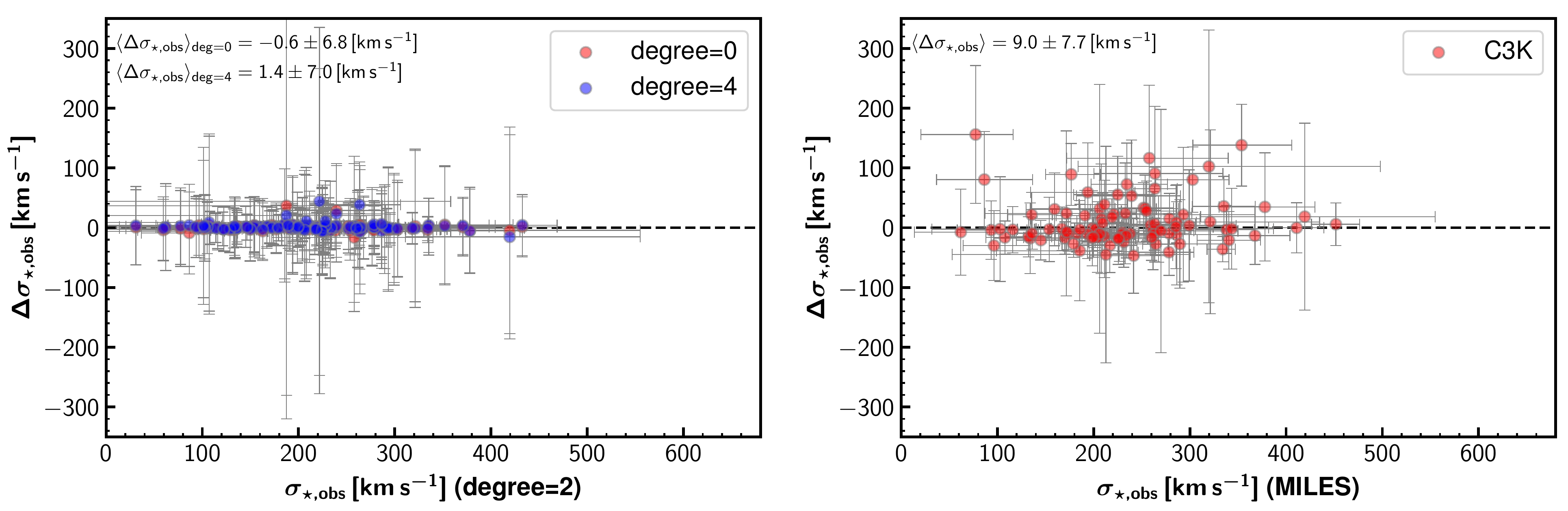}
    \caption{Left panel: difference between stellar velocity dispersions measured in the default setting, i.e., with a second-order additive polynomial function, and those measured without any additive polynomial function (red circles) and with a fourth-order additive polynomial function (blue circles). Right panel: difference between stellar velocity dispersion measured using the MILES stellar spectral library and that based on the C3K stellar spectral library. }
    \label{fig:ppxf_test}
\end{figure*}

To check how the measurements are affected by different assumptions about the order of the additive polynomial, we have also conducted the first step of the fitting process with no additive polynomial function and the fourth-order additive polynomial function. The left panel of Figure \ref{fig:ppxf_test} shows the difference in stellar velocity dispersion under different assumptions of the additive polynomial function. We found no systematics depending on the choice of the additive polynomial function. The mean difference between the case with no (fourth-order) additive polynomial function and the default second-order polynomial function is $-0.6\pm6.8\ (1.4\pm 7.0 )\, {\rm km\, s^{-1}}$, respectively. Therefore, our measurements are robust against the choice of the additive polynomial function. 

Next, we have repeated the fitting procedure using the C3K stellar spectral libraries \citep{Byrne_2022} from the FSPS models \citep[][]{conroy_2010} instead of the MILES stellar libraries. The right panel of Figure \ref{fig:ppxf_test} shows the difference in stellar velocity dispersion in the case of MILES libraries and the C3K libraries. The difference between the case fitting with C3K libraries and that with default MILES libraries is not significant ($9.0\pm7.7\, {\rm km\, s^{-1}}$), although the scatter in this test is larger than that in the tests for the additive polynomial. This means that the choice of the stellar spectral libraries does not significantly affect the following results.

\section{Correction to the stellar velocity dispersion within the effective radius}
\label{app:sigmacorr}
The observed stellar velocity dispersion is not necessarily the stellar velocity dispersion within the effective radius, depending on the profile of galaxies and the location in the NIRSpec MSA shutter. Therefore, it is important to correct the observed values to those within the effective radius ($\sigma_{\star, e}$), as done in the previous studies. In this work, we slightly modified the methodology presented in \citet{vandesande_2013} and consider the offset of the sources from the shutter center.

Firstly, the intrinsic kinematic profile of quiescent galaxies is assumed to be that of the elliptical galaxies in the local Universe, as follows.
\begin{equation}
    \sigma(r) = \sigma_{\rm cst}\left (\frac{r}{R_{\rm e, {\rm smj}}} \right )^d \label{eq:1},
\end{equation}
where $R_{e, {\rm smj}}$ is the effective radius along the semi-major axis, and $\sigma_{\rm cst}$ is the stellar velocity dispersion at $r=R_{e, {\rm smj}}$. We assume $d=-0.089$, as suggested in \citet{vandesande_2013}. To assess the sensitivity of the correction factor to the assumed value of $d$, we test by adopting two alternative values: $d=-0.1$, near the steepest end of the range assumed in local early-type galaxies \citep[e.g.,][]{Treu_1999}, and a steeper slope of $d=-0.15$. The resulting percentage changes in the correction factor relative to our fiducial choice vary across the sample. The 16th, 50th, and 84th percentiles of these changes are $(-0.6\%,\, -0.2\%,\, 0.0\%)$ for $d=-0.1$ and $(-3.7\%,\, -1.2\%,\, 0.3\%)$ for $d=-0.15$, which are much smaller than the typical uncertainty of the stellar velocity dispersion. Using the functional form of $\sigma(r)$, stellar velocity dispersion within the effective radius, $\sigma_{\star, e}$, is determined as:
\begin{equation}
    \sigma^2_{\star, e} = \frac{\int_0^{R_{\rm e,smj}}\sigma^2(r) I_{\rm gal}(r) 2\pi r dr }{\int_0^{R_e} I_{\rm gal}(r) 2\pi r dr }, \label{eq:2}
\end{equation}
where $I_{\rm gal}$ is the surface brightness function of galaxies at rest-frame $0.5\, {\rm \mu m}$. Also, the stellar velocity dispersion measured within a shutter is determined as follows:
\begin{equation}
\sigma_{\rm \star,obs}^2  = \frac{\Sigma_x\Sigma_y [\sigma^2 (x,y) I_{\rm gal}(x,y)] \otimes {\rm PSF} \delta x \delta y}{\Sigma_x\Sigma_y [{I_{\rm gal}(x,y) \otimes {\rm PSF}]}  \delta x \delta y}, \label{eq:3}
\end{equation}

where $x$ and $y$ correspond to the spatial axis and spectral dispersion axis in the 2D spectra, $\sigma (x,y)$ is the $\sigma (r)$ in the case of the two-dimensional space (i.e., $r=\sqrt{x^2+y^2}$), and {\rm PSF} is the point spread function. 

Equation \ref{eq:3} means that the observed stellar velocity dispersion $\sigma_{\rm \star,obs}$ and surface brightness profile give the amplitude of the intrinsic kinematic profile (i.e., $\sigma_{\rm cst}$). To determine it, we use the best-fit S\'ersic profile at the rest-frame $0.5\, {\rm \mu m}$ determined in Section \ref{subsec:morph} as $I_{\rm gal}$. The actual relative location of the source from the shutter center is employed here so that the effect from the spatial offset can be considered. Also, we assume the shape of the point spread function to be Gaussian with the empirical full width at half maximum at rest-frame $0.5\, {\rm \mu m}$ reported in JDox \footnote{\url{https://jwst-docs.stsci.edu/jwst-near-infrared-camera/nircam-performance/nircam-point-spread-functions\#gsc.tab=0}} for simplicity. The integration is conducted for three MSA shutters, typical of most of the observations used in our spectral sample. The weighted function in the extraction of the 1D spectra is considered in \citet{vandesande_2013}, but we ignore it for simplicity. By inserting the obtained $\sigma_{\rm cst}$ into Equation \ref{eq:2}, we estimate the $\sigma_{\star,e}$. 

\section{Best-fit values of parameters in the stellar velocity dispersion--stellar mass relation}
\label{app:summary_msigma}
\begin{figure*}
    \centering
    \includegraphics[width=0.9\linewidth]{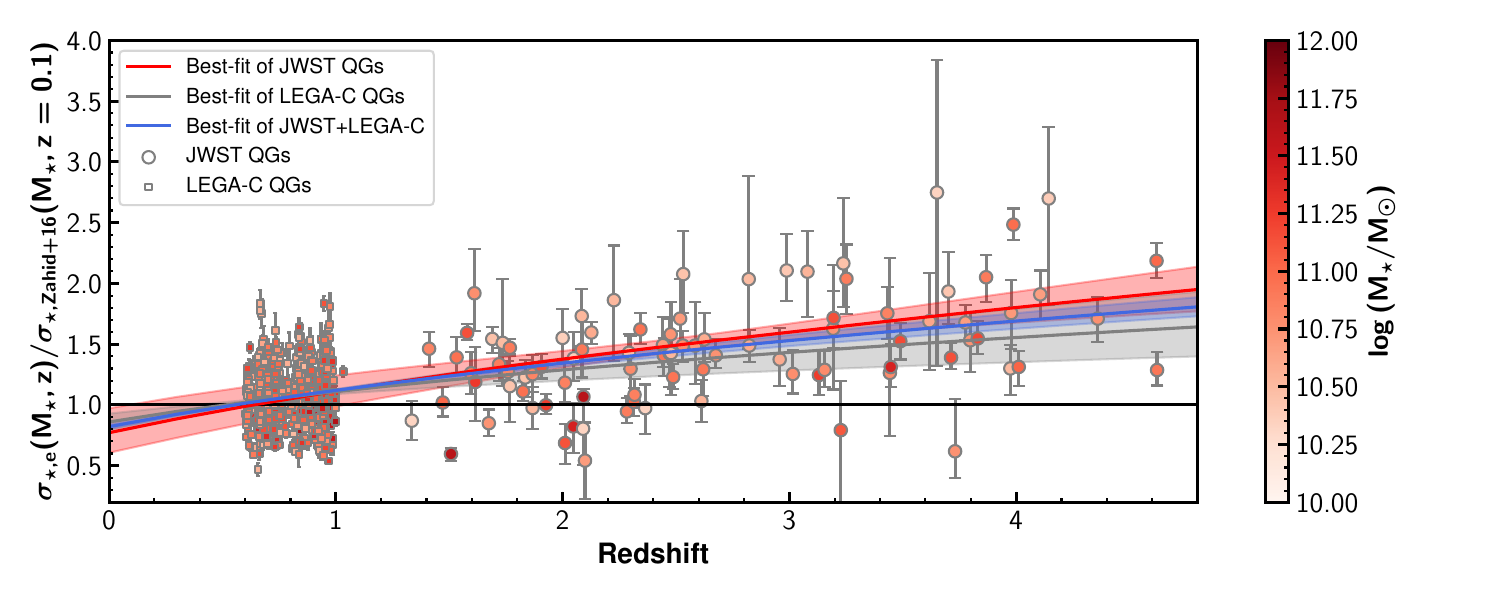}
    \caption{Ratio between the relation in the local Universe \citep[][]{Zahid_2016} and the relations using our JWST quiescent galaxies (red line), LEGA-C quiescent galaxies (gray line), and both samples (blue line). In the background, we show individual values of JWST quiescent galaxies (circle markers) and LEGA-C quiescent galaxies (square markers).}
    \label{fig:sigmaevo}
\end{figure*}

In Table \ref{tab:msigma}, we summarized the best-fit values of parameters in the stellar velocity dispersion--stellar mass relation ($\sigma_{\star,e}(M_\star, z) /{\rm km\, s^{-1}}= \sigma_{b,z=0} (1+z)^{\,\beta} \left({M_\star}/{M_b} \right)^{0.293}$) in the case of using our JWST sample, using the LEGA-C sample \citep{deGraaff_2021}, and using these two samples combined. We also show the redshift evolution of the stellar velocity dispersion from these best-fits in Figure \ref{fig:sigmaevo}.

\begin{table}[h]
    \centering
    \begin{tabular}{l|c|c|c}
    \hline
        Sample  & $z$ range &$\sigma_{b,z=0}$ & $\beta$  \\
        \hline
        JWST & [1.3, 4.6] & $91_{-20}^{+24}$  & $0.53_{-0.18}^{+0.18}$ \\
        LEGA-C & [0.6, 1.0]  &$101.7_{-7.8}^{+8.1}$& $0.37_{-0.13}^{+0.14}$ \\
        JWST+LEGA-C & [0.6, 4.6] & $97.1_{-2.4}^{+2.2}$&$0.45_{-0.04}^{+0.04}$\\
        \hline
    \end{tabular}
    \caption{Summary of the best-fit values of parameters in the stellar velocity dispersion--stellar mass relation in three different cases of the sample. }
    \label{tab:msigma}
\end{table}

\section{Contribution of the stellar rotation}
\label{app:rotation}
\begin{figure}[h]
    \centering
    \includegraphics[width=1.0\linewidth]{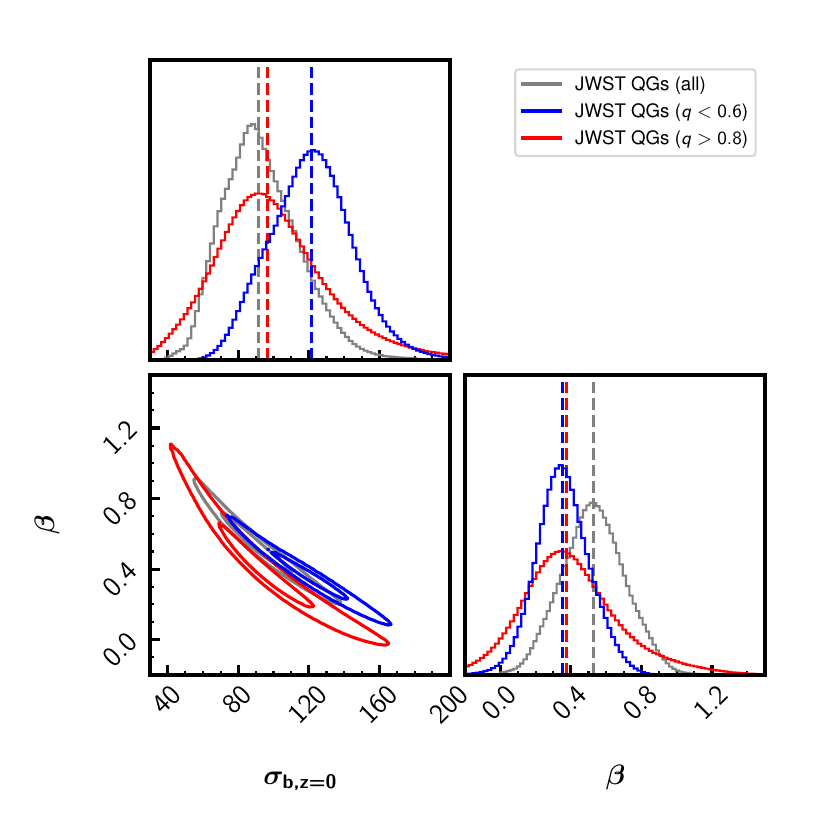}
    \caption{Corner plot of the posterior distribution of the parameters $\beta$ (redshift evolution factor) and $\sigma_{b,z=0}$ (intercept of the relation at $z=0$). The gray, blue, and red lines correspond to the cases of all of our sample, sources with axis ratio $q<0.6$, and those with $q>0.8$. The vertical dashed lines in each color correspond to the median value of each posterior distribution.}
    \label{fig:msigma_corner_q}
\end{figure}

\begin{figure}[h]
    \centering
    \includegraphics[width=1.0\linewidth]{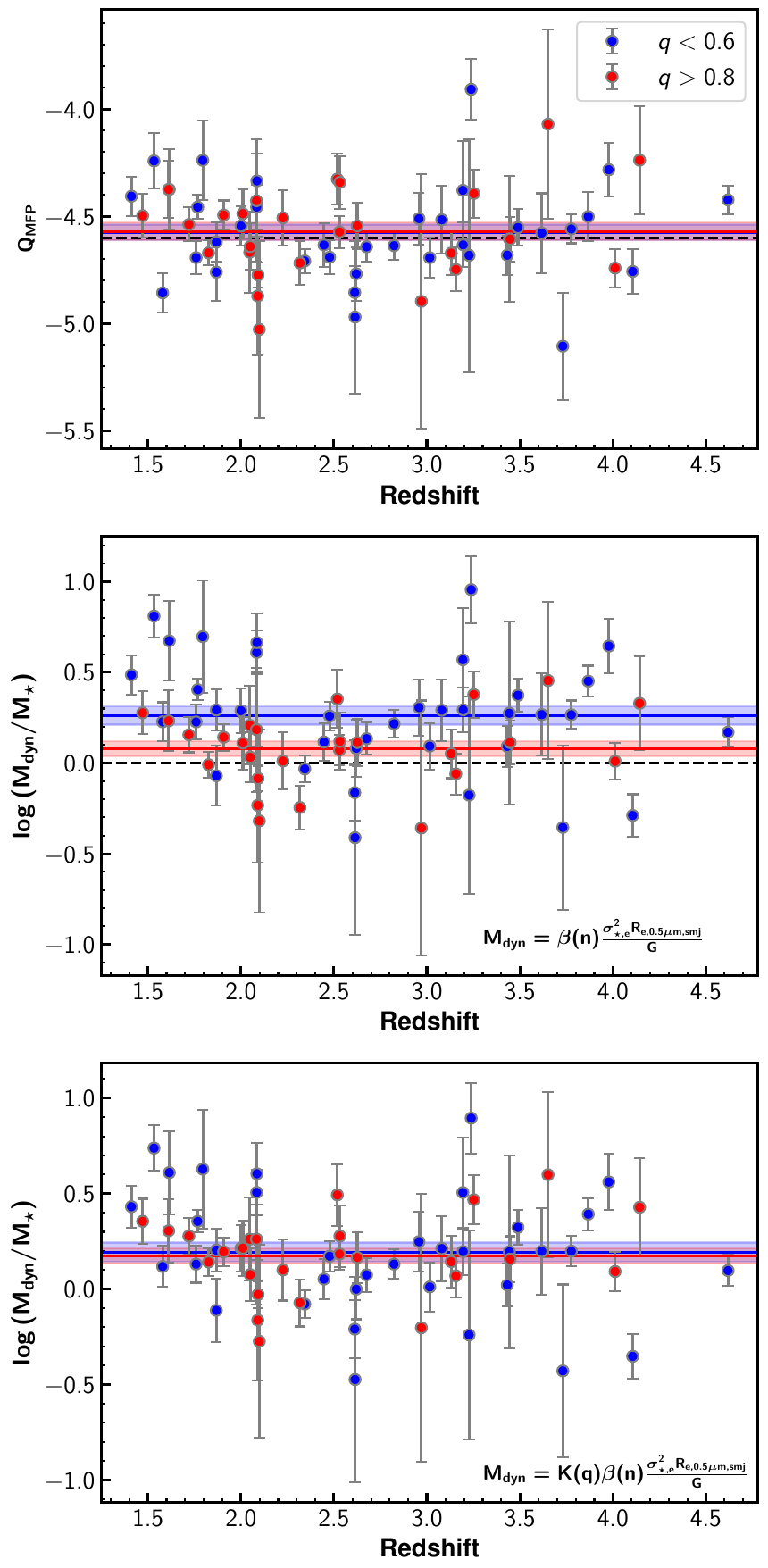}
    \caption{Top panel: The MFP diagnostic $Q_{\rm MFP}$ as a function of redshift. Sources with axis ratio $q<0.6$ are shown in blue, whereas those with $q>0.8$ are shown in red. Their mean and its $1\sigma$ error are shown as a solid line and a hatched region with each color, respectively. Middle panel: The dynamical-to-stellar mass ratio in the case of using the formulation of \citet{cappellari_2006} for measurements of dynamical mass estimates. The meanings of markers and lines are identical to those in the top panel. Bottom panel: The same figure as the middle panel, but dynamical mass is estimated by the formulation of \citet{vanderwel_2022}.} 
    \label{fig:rotationeffect}
\end{figure}

Figure \ref{fig:msigma_corner_q} shows the posterior distribution of parameters in fitting the stellar velocity dispersion--stellar mass relation in the same way as in Section \ref{subsec:sigmamass}, but only focusing on the subsample with axis ratio $q<0.6$ and that with $q>0.8$. Also, in Figure \ref{fig:rotationeffect}, the offset in the MFP and the dynamical-to-stellar mass ratio based on the two formulations for dynamical mass estimates are shown for low- and high-axis-ratio subsamples. 

\section{Dependency of the formation redshift on dynamical properties}
\label{app:zform_dependence}
\begin{figure*}
    \centering
    \includegraphics[width=0.9\linewidth]{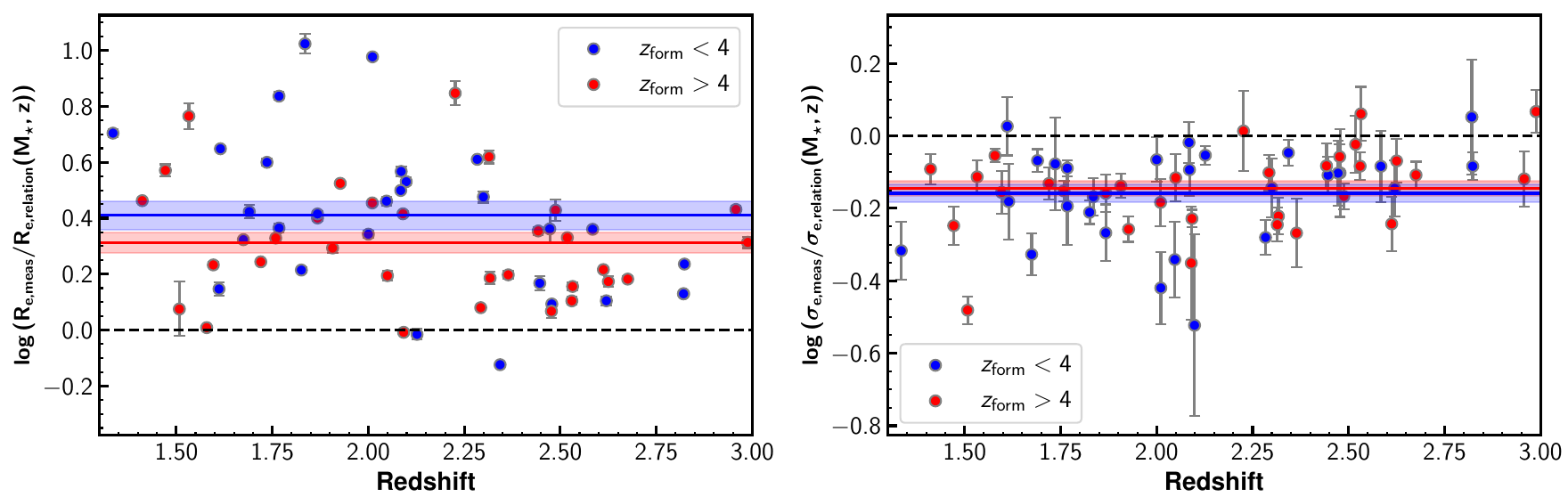}
    \caption{Left panel: Log-difference between the observed sizes and those expected from the size--stellar mass relation in Equation \ref{eq:10} given their stellar mass and redshift. Sources with formation redshift $z_{\rm form}>4$ are colored in red, whereas those with formation redshift $z_{\rm form}<4$ are colored in blue. Their average and error are shown in red and blue solid lines and shaded regions. Right panel:  Difference between the observed stellar velocity dispersion and that expected from the stellar velocity dispersion--stellar mass relation in Equation \ref{eq:9} given their stellar mass and redshift. The meaning of the markers, lines, and shaded regions is the same as the left panel. }
    \label{fig:zform-size}
\end{figure*}

Figure \ref{fig:zform-size} shows the ratio between the observed size and the expected value from Equation \ref{eq:10} given their stellar mass and redshift, and that between the observed stellar velocity dispersion and the expected value from Equation \ref{eq:9}.

\end{appendix}

\end{document}